\documentclass[letterpaper]{article} 
\usepackage[ccby]{aaai2027}  
\usepackage[hyphens]{url}  
\usepackage{graphicx} 
\usepackage{natbib}  
\usepackage{caption} 
\usepackage{algorithm}
\usepackage{algorithmic}

\usepackage{newfloat}
\usepackage{listings}
\DeclareCaptionStyle{ruled}{labelfont=normalfont,labelsep=colon,strut=off} 
\floatstyle{ruled}
\newfloat{listing}{tb}{lst}{}
\floatname{listing}{Listing}

\usepackage{booktabs}

\usepackage{tabularx}
\usepackage{subcaption}
\usepackage{amsmath}
\usepackage{amssymb}
\usepackage{appendix}
\usepackage{multirow}
\usepackage{tcolorbox}
\usepackage{cleveref}
\tcbset{
    promptbox/.style={
        colback=gray!4!white,
        colframe=gray!50!black,
        fonttitle=\bfseries,
        sharp corners,
        boxrule=0.8pt,
        top=8pt,
        bottom=8pt,
        left=10pt,
        right=10pt
    }
}

\tcbuselibrary{breakable, skins}
\newcounter{promptctr}
\crefname{promptctr}{prompt}{prompts}
\Crefname{promptctr}{Prompt}{Prompts}

\newenvironment{promptbox}[1]{%
  \refstepcounter{promptctr}%
  \begin{tcolorbox}[
    breakable,
    colback=gray!5,
    colframe=gray!60!black,
    fonttitle=\bfseries,
    title={Prompt~\thepromptctr: #1},
    fontupper=\ttfamily\small,
    left=2mm, right=2mm, top=1mm, bottom=1mm
  ]
}{%
  \end{tcolorbox}
}

\crefname{appendix}{suppl.}{suppl.}
\Crefname{appendix}{Suppl.}{Suppl.}
\crefname{subappendix}{suppl.}{suppl.}
\Crefname{subappendix}{Suppl.}{Suppl.}
\crefname{subsubappendix}{suppl.}{suppl.}
\Crefname{subsubappendix}{Suppl.}{Suppl.}
\title{ClimateWeb:\\ A Multimodal Graph Dataset of Authored and Received Climate Discourse on $\mathbb{X}$}
\author{
    Ching-Yun Cheng\textsuperscript{\rm 1}\equalcontrib, 
    Chien-Yun Lin\textsuperscript{\rm 1}\equalcontrib, 
    Anh-Nhat Nguyen\textsuperscript{\rm 1}\equalcontrib, 
    Kexin Zhang\textsuperscript{\rm 1}\equalcontrib, \\
    Isaac Bravo\textsuperscript{\rm 2}, 
    Margret Keuper\textsuperscript{\rm 1, \rm 3}, 
    Katharina Prasse\corresponding\textsuperscript{\rm 1}
}
\affiliations{
    \textsuperscript{\rm 1}Data and Web Science Group, University of Mannheim 
    \textsuperscript{\rm 2}Technical University of Munich\\
    \textsuperscript{\rm 3}Max-Planck-Institute for Informatics, Saarland Informatics Campus\\

    katharina.prasse@uni-mannheim.de
}

\begin{document}

\maketitle

\begin{abstract}
Climate change poses an unprecedented threat to global ecological stability and human society, demanding rapid and evidence-based solutions.
Online climate communication plays a pivotal role in directing public focus and fostering engagement toward climate action, yet communicators lack evidence about how messages travel through heterogeneous and polarized online networks.
To address this, we present \textit{ClimateWeb}, a large-scale multimodal knowledge graph capturing image-bearing climate discourse on $\mathbb{X}$ (2019–2022), comprising 2,272,218 tweets, 2,784,446 replies, and 910,592 users with preserved interaction topology. \textit{ClimateWeb} distinguishes each user's authored content from the content directed at them — the interplay that echo-chamber analysis requires — and enriches posts with sentiment, emotion, rhetorical style, named entities, topics, and image-derived visual labels, and users with actor types, communities, and brokerage roles. Key automatic annotations are validated against human-labeled reference sets; topics are assessed via coherence.
We demonstrate \textit{ClimateWeb}’s utility through two example analyses: 
a study relating authored–received content gaps to community-level network isolation, and an engagement benchmark in which tabular foundation models match a full AutoGluon ensemble with 0.34\% of the training labels. We release \textit{ClimateWeb} in privacy-preserving form. 

\end{abstract}

\begin{links}
     \link{Dataset \& Code}{https://climateweb.github.io/}
\end{links}

\section{Introduction}
Climate change is an urgent, escalating threat to public health, resource security, energy systems, and global stability, while time is running out to prevent irreversible impacts \cite{WHOEurope_ClimateHealthCrisis_2026}.
However, \citet{baker2025vertical} document a persistent gap between mitigation promises and implemented policies. In this context, communication processes can help address these institutional and political gaps by supporting public understanding, political efficacy, participation, and mobilization around climate action. Climate communicators - NGOs, scientists, journalists, activists, and public institutions - therefore need evidence about how messages circulate through heterogeneous and sometimes polarized online audiences.
Social media platforms have become a prominent channel in which climate change information is produced, framed, contested, and circulated. \textit{UN Climate Change} alone reaches close to 1M followers on X, and platform-level activity around events such as the annual COPs regularly reaches tens of millions of impressions.

Over the past decade, climate change communication research has followed this shift, drawing on social media data to study public discourse at scale, e.g., \cite{pearce2019, williams2015, gardam2025, bravo2025global, zeng2024understanding}.
Communication research has assessed diverse data samples at varying scales; however, dataset publication is seldom part of the publication. 
At the same time, AI research has developed methods for subtasks, e.g., sentiment analysis, image classification, and community detection, along with datasets for method evaluations, e.g., \cite{tonneau2025hateday, wu2023smp}.
Other datasets are designed for the larger task of evaluating communication strategies \cite{reddit_pushshift, telegram_pushshift}. 
To date, no such resource exists for climate change discourse; the focus lies on content  \cite{prasse2023towards, effrosynidis2022climate}.

Social media datasets can be generally divided into two categories:
Interaction-based benchmarks for community detection and link prediction, e.g., \cite{mai2023dynamic, socialdataset2025} and content-focused resources, e.g., \cite{mumin2022,tonneau2025hateday}. Few datasets contain elements of both categories, e.g., \cite{socialdataset2025, wu2023smp}.
Multimodal signals, which are central to how climate messages are perceived and remembered \cite{Casas2019, chapman2016,grabe2009image, paivio1968pictures}, are largely absent. 
To date, no climate-centric resource combines large-scale interaction structure, multimodal content, and validated node-level attributes in a single graph.

\begin{figure*}[t]
    \centering
    \includegraphics[width=0.9\textwidth]{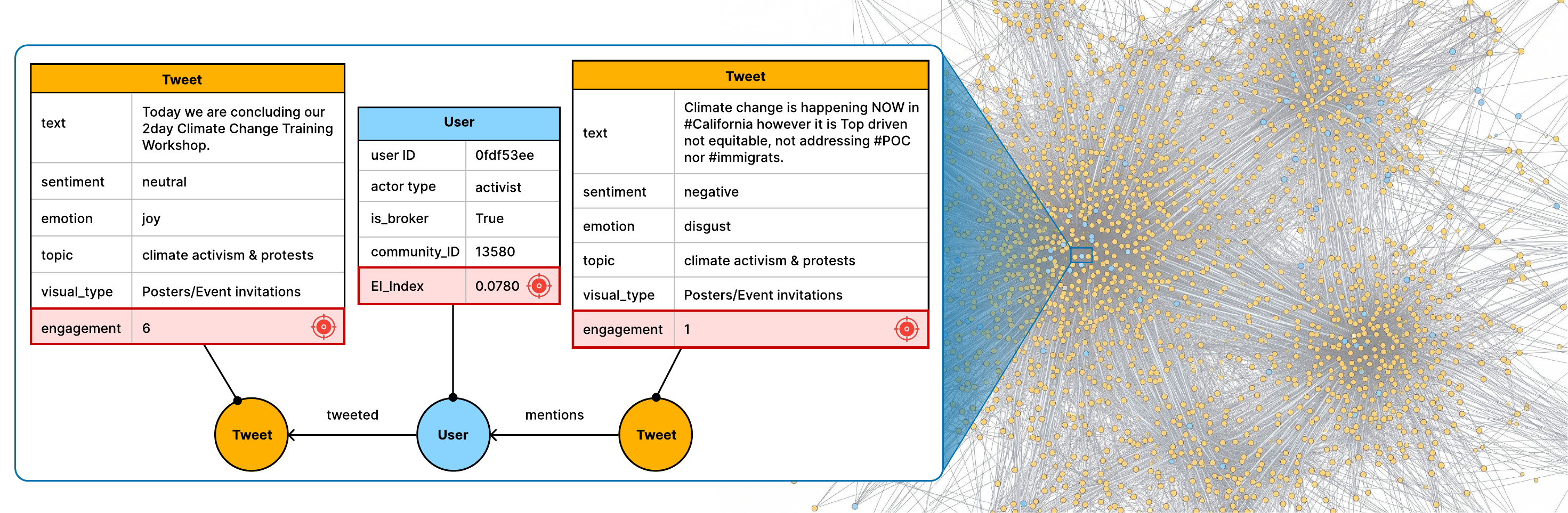}
    \caption{\textit{ClimateWeb} comprises 910{,}592 $\mathbb{X}$ users, 2{,}272{,}218 tweets, and 2{,}784{,}446 replies and their 12{,}333{,}396 interactions, enriched with both content and network features relevant for climate change discourse analysis. The red highlight indicates the analysis target, i.e., tweet engagement and polarization, operationalized using the $E-I$ Index \cite{krackhardt1988informal}.}
    \label{fig:wide_figure}
\end{figure*}


We introduce \textit{ClimateWeb}, visualized in \Cref{fig:wide_figure}, a large-scale multimodal knowledge graph of climate change discourse on $\mathbb{X}$ (formerly Twitter), covering January 2019 through December 2022. \textit{ClimateWeb} contains 2{,}272{,}218 image-bearing tweets retrieved through specified climate-change queries, and 910{,}592 users organized in a directed graph modeling the interactions \textit{authors}, \textit{mentions}, and \textit{reply}. 
We deliberately focus on directed interactions, which are less studied than retweet networks \cite{cinelli2021echo}
We enrich post nodes with textual, visual, topical, and affective attributes and user nodes with actor-type and structural attributes. While key automatically generated labels are evaluated against human-annotated reference sets, topic assignments are assessed separately using coherence rather than human ground truth. 
We demonstrate \textit{ClimateWeb} through two analyses. First, we examine whether community-level polarization, measured using the Krackhardt E–I index \cite{krackhardt1988informal}, can be associated with tweet content. 
Moreover, we benchmark engagement prediction and evaluate tabular foundation models.
Both analyses are demonstrations: they illustrate the questions the dataset supports and provide reference protocols for method comparison; settling the underlying communication-science questions requires dedicated designs beyond this paper's scope.
The dataset creates impact as a resource for climate change communication researchers, who analyze \textit{ClimateWeb} and share insights with climate change communication agents and organizations.


\paragraph{Main contributions:}
\begin{enumerate}
    \item \textbf{A climate-communication graph dataset.} \textit{ClimateWeb} is, to our knowledge, the first climate-specific resource at this scale to combine multimodal post attributes, user roles, and preserved interaction topology, comprising 2{.}3~M tweets and 0{.}9~M  users. We release the full dataset in a privacy-preserving form to facilitate follow-up work.

    \item \textbf{A documented and evaluated enrichment pipeline.} We automatically extend content and structure features. We make our data enrichment pipeline transparent and reproducible by releasing our code and manual annotations.

    
    \item \textbf{Two example analyses with reusable protocols.} We assess the association between polarization and content features and predict tweet engagement. We show the effectiveness of tabular foundation models and release splits, evaluation code, and baseline results. 
\end{enumerate}

\section{Related Work}
\label{sec:related}

\paragraph{Climate Change Communication in Social Media} studies how platforms, audiences, and imagery shape public engagement \cite{pearce2019, zeng2024understanding}. 
Visual content is central to how (climate) messages are perceived \cite{chapman2016, Casas2019}; recent work clusters climate images on $\mathbb{X}$ into visual frames \citep{prasse2025spy} and analyses the emotional and engagement effects of images in climate change discourse  \citep{bravo2025global}.
Most similar to our work, \citet{cann2021ideological} analyze Twitter as a graph, where they investigate the ideological structure of URL sharing. 
Given that climate-communication studies are designed to answer substantive questions, most works do not release their dataset, e.g., \cite{cann2021ideological, bravo2025global, mooseder2023social}. 
Data access is further constrained by platform policies, copyright, and user-privacy protection. 
\textit{ClimateWeb} addresses this methodological gap by releasing an anonymized and enriched representation of climate discourse along with construction and evaluation pipelines.


\paragraph{Multimodal and Graph-Based Social-Media Datasets}
is divided into interaction-based and content-focused datasets \cite{hartmann2025systematic}.
Interaction-based benchmarks preserve network structure but offer little content: ego-Twitter \citep{mcauley2012learning} covers social circles of 81k
users, Fedivertex \citep{fertivertex_2026} targets decentralized platforms, and recent multimodal graph datasets remain below 20k nodes \cite{mai2023dynamic, socialdataset2025}-too small to observe
community-scale polarization dynamics. 
Content-focused resources are instead built around external targets: MuMiN \cite{mumin2022} links tweets to fact-checked misinformation, HateDay \citep{tonneau2025hateday} annotates 240k tweets sampled from a single day for multilingual hate speech detection, and \citet{ali2023social} combine hate-speech classification with community detection on 27k tweets.
Such resources capture what users say or link to, but not the authored/received interplay that echo-chamber analysis requires, and they largely discard interaction topology.
Large-scale resources such as the Reddit and Telegram Pushshift datasets \cite{reddit_pushshift,telegram_pushshift} allow for the partial reconstruction of the communication graph, as they contain linkable attributes.
Similarly, \citet{wu2023smp} provide a social media dataset with network elements such as user popularity and the timestamps of tweets.
\citet{socialdataset2025} release a graph dataset of multimodal social-media data and propose a heterogeneous graph-learning framework for sentiment analysis. 
\Cref{app:datasetcomparison} positions \textit{ClimateWeb} in this landscape: to our knowledge, it is the first climate-specific dataset at this scale to combine image-bearing posts, observed authorship and interaction relations, and user-level structural roles, along with a documented evaluation pipeline and manual annotations for 5 features. 
Its contribution is therefore the integration of these features for climate-communication research, not the invention of large-scale multimodal social graphs in general.

\paragraph{Polarization and Engagement Prediction} are key tasks in communication research.
Polarization and echo chambers have been studied on X/Twitter in political retweet networks \citep{conover2011political, cinelli2021echo}, parliamentary communication \citep{esteve2018echo, vanVliet2021}, news exposure \citep{masip2020incidental}, and propaganda networks \citep{guarino2020characterizing}. 
Several works focus on climate change discourse polarization \cite{williams2015, kolicecho2025, falkenberg2022growing, moernaut2022hot}, where \citet{kolicecho2025} focus on retweet patterns. 
However, conceptualizations and operationalizations vary widely across studies \citep{hartmann2025systematic}, and affective climate polarization has only recently been formalized \citep{huddart_conceptualizing_2025}. 
We adopt a transparent structural proxy, i.e., the per-community Krackhardt $E-I$ Index \citep{krackhardt1988informal}, and test its association with multimodal content. 
For engagement, prior climate work examines how visual frames affect interaction \citep{bravo2025global}; our engagement task complements this by comparing author-history and content features as predictors at corpus scale.
Engagement prediction has been studied using various definitions of engagement \cite{wu2023smp, ma2025customer, bravo2025global, peters2024context}.
\textit{ClimateWeb} models engagement as like, retweet, share, and reply counts.


\section{\textit{ClimateWeb} Dataset}
\label{sec:dataset}
\begin{figure}[ht]
    \centering
    \includegraphics[width=0.4\linewidth]{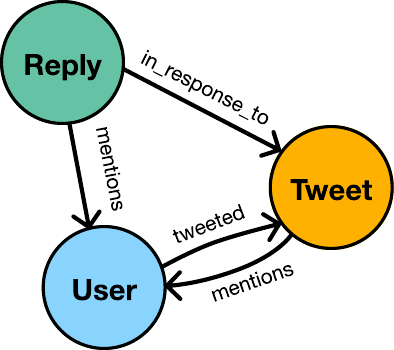}
    \caption{\textit{ClimateWeb} knowledge graph schema contains three node types and four directed edge types.}
    \label{fig:kg_schema}
\end{figure}

\textit{ClimateWeb} contains 4 years of social media ($\mathbb{X}$) data sampled in accordance with climate change literature. 
This data was automatically enriched to contain climate discourse-relevant attributes and anonymized to preserve users' privacy.
The graph topology (\Cref{fig:kg_schema}) contains three types of nodes and four types of edges. 
Descriptive statistics for the node and edge types can be found in \Cref{app:climateweb_schema} along with a detailed \textit{ClimateWeb} schema.

\subsubsection{Data Collection}
\label{subsec:dataset_overview}
was based on (1) keywords in the tweet text (``climate change'' OR ``climatechange'' OR ``\#climatechange''), (2) the presence of at least one image, and (3) time period (Jan. 2019 to Dec. 2022).
The tweets have been scraped in Q1/2023 using the Twitter Academic API, in conjunction with the attached images and metadata. 


\subsubsection{User Privacy, \& Copyright} 
is ensured by removing all unique user and tweet identifiers and replacing tweet text with a paraphrase and images with their captions.
We anonymize the tweet text before paraphrasing and prompt Gemma4-31B \cite{gemmateam2026gemma4} to generate privacy preserving captions. 
The results are validated as described in \Cref{app:anonym}.
On 1{,}200 tweets (300 per year), 82.5\% of sentiment labels are unchanged after paraphrasing (Cohen's $\kappa = 0.70$), and recomputing engagement predictions from the anonymized text changes RMSLE by at most 0.006 (\Cref{app:fidelity}).
Additionally, we include visual attributes in accordance with climate change communication research by \citet{bravo2025viral}.
This spans five visual themes, i.e., animals, climate action, consequences, image format/type, and setting/background; as described in \Cref{app:images}.
To hinder re-identification, we remove the second and minute from the timestamps.
We release \textit{ClimateWeb} as a gated dataset on HuggingFace for research under the CC BY license for all generated features. Raw content remains under copyright by $\mathbb{X}$ and is subject to the developer terms.



\subsection{Tweet Node Extension} 
We enrich all tweet nodes with six semantic and affective attributes relevant for climate discourse analysis: sentiment, emotion, rhetorical style, named entities, topics, and themes.
\subsubsection{Communication Style} consists of sentiment, classified as \textit{positive}, \textit{neutral}, or \textit{negative} using XLM-T \citep{barbieri-etal-2022-xlm}. Further, TweetNLP \citep{camacho-collados-etal-2022-tweetnlp_senti} assigns scores for 11 emotions, i.e., anger, anticipation, disgust, fear, joy, love, optimism, pessimism, sadness, surprise, and trust, and the highest-scoring class is stored as the dominant emotion.
Rhetorical style is classified following the four-category framework of \citet{levi2025dialogues}: emotional appeals, logical reasoning, positive self-construction, and negative representation of the other. 
Qwen2.5-7B-Instruct classifies each tweet via few-shot prompting.
Named entities (18 types) are extracted using spaCy's \texttt{en\_core\_web\_trf} transformer pipeline \cite{spacy} and consist of a breadth of entities ranging from persons over laws to numeric values. 
All options are reported in \Cref{tab:spacy_ner}.

\subsubsection{Topic Extraction and Theme Modeling} starts with extracting a tweet's \textit{topic} using BERTopic~\citep{grootendorst2022bertopic}, which uses BAAI/bge-base-en-v1.5 embeddings, UMAP, and HDBSCAN to produce 2{,}255 initial topics, with 51.1\% of tweets classified as outliers. We reassign outliers using a weighted combination of c-TF-IDF and embedding similarity. This procedure reassigns 96.6\% of the outliers and increases $C_V$ coherence from 0.398 to 0.479.
We then use Qwen3-30B-A3B to merge related topics, as proposed by \citet{janssens2025llm}. We map the resulting 35 topics into five broader climate-discourse \textit{themes} adapted from \citet{kirilenko2012climate} by providing definitions to Gemini 3 Pro \cite{gemini3pro_modelcard}. 

\subsubsection{Evaluation against human annotated ground truth} for sentiment, emotion, rhetorical style, and named entity recognition.
Two annotators independently labeled reference sets of 800-1,897 tweets per task, with a third resolving disagreements via majority voting; these labels were used solely for assessing annotation quality. 
Topic modeling is evaluated using $C_V$ coherence, following \citet{janssens2025llm}. 
\Cref{tab:tweet_ext_overview} reports the reliability of the five enriched tweet-level attributes. 
More details in \Cref{app:ha}.

\begin{table}[ht]
\centering
\small
\setlength{\tabcolsep}{9pt}
\begin{tabular}{lll}
\hline
\textbf{Property} & \textbf{Evaluation} & \textbf{Score} \\
\hline
Topic (35 cls.)           & $C_V$ coherence        & 0.479 \\
Sentiment (3 cls.)        & Human ($N$=900)         & 0.962 \\
Emotion (11 cls.)         & Human ($N$=900)         & 0.762 \\
Rhetorical style (4 cls.) & Human ($N$=800)         & 0.826 \\
Named entities (18 cls.)  & Human ($N$=1,704)       & 0.789 \\
\hline
\end{tabular}
\caption{Performance evaluation across five tweet node attributes. Quality is measured using $C_V$ topic coherence and human-validated weighted $F_1$ scores ($N = 800\text{-}1{,}704$).}
\label{tab:tweet_ext_overview}
\end{table}

\subsection{User Node Extension}
\label{sec:user_attr}
We profile every \emph{active} user along two complementary dimensions, identity and structure. Of the 910{,}592 users in the graph, 212{,}697 ($23.4\%$) are active, i.e., connected to at least four tweets or replies (\Cref{subsec:dataset_overview}), while the remaining 697{,}895 lack the minimal content basis for profiling.
We aggregate \textit{ClimateWeb}'s active users into \textit{ClimateWeb\_User}, which contains only user nodes and edges describing their interaction, as described in \Cref{app:edges}. We then extend this graph in two dimensions:
The first is an \textbf{identity} dimension, where we assign every user an actor type that captures their discursive role (e.g., journalist, politician, citizen). The second is a \textbf{structural} dimension, where we locate each user within the user-to-user interaction network at two scales: the \emph{community} level (which community a user belongs to) and the \emph{brokerage} level (whether a user bridges communities).


\subsubsection{User Identity}
is assigned to every active user, i.e., journalist, politician, activist, NGO, scientist/academic, citizen, and organization. 
We represent every active user by building a user document from profile metadata (e.g., description and verification status), tweets, mentions, and replies; embed the user's most engaging recent content with \path{all-MiniLM-L6-v2}~\cite{reimers-2019-sentence-bert,wang2020minilm}; and append the tweet count, yielding a 385-dimensional vector. To keep the representation reliable for users with little content, the text embedding adaptively blends a user's tweets with their profile description, up-weighting the description when the tweet signal is sparse, as detailed in \Cref{app:features}.

We draw a 10\% sample of 20{,}998 users, stratified by user interaction so that high- and low-degree users are proportionally represented (\Cref{app:sampling}), and classify each user's document with a zero-shot ensemble of three instruction-tuned LLMs (Qwen2.5-7B, Llama-3.1-8B, and Mixtral-8x7B).
We combine their predictions by majority vote, breaking ties with Mixtral, the strongest single model (\Cref{tab:llm_models}). We validate against 800 users labeled by two independent annotators, with a third resolving disagreements (\Cref{app:actor_type}).
The ensemble attains a higher macro F1 than the best single model at near-equal accuracy ($0.610$ vs.\ $0.590$ macro F1; $66.6\%$ vs.\ $67.1\%$ accuracy; \Cref{tab:llm_models}), indicating more balanced performance across the rare actor types. 
For context, the two annotator pairs agree with each other on 62–63\% of users ($\kappa \approx 0.51$) in \Cref{tab:actortype}, so the ensemble's 66.6\% accuracy is on par with human annotator agreement for this taxonomy.

We propagate the ensemble labels as seed labels with DeepGraphSAGE, a 4-layer GraphSAGE variant with residual connections and batch normalization to mitigate oversmoothing. We set the depth so that message passing reaches most of the graph: the mean shortest path among the \textit{ClimateWeb\_User} is 3.52 hops, and four layers cover 93.6\% of all node pairs. 
Trained on the 20{,}998 seed-labeled users under a stratified 70/15/15 split and applied to the remaining 191{,}699 active users, it reaches 73.5\% accuracy and 65.9\% macro F1 against the LLM-ensemble labels of the 3{,}150 test split users. 
Because these targets are themselves LLM output, we also evaluate against an independent human test set. 
All 800 human-annotated users belong to the test split. Against human labels, the propagated labels reach 62.1\% accuracy and 53.4\% macro F1, close to the LLM seed labels on the same users (66.6\%; 61.0\% macro F1) and to human inter-annotator agreement (62–63\%), while covering all active users (\Cref{tab:actor_per_class}).
The inferred labels are also structurally coherent with the \textit{ClimateWeb\_User} and consistent with prior network studies of online discourse~\cite{gonzalez2013broadcasters,conover2011political}: Politicians, NGOs, and Activists form the high-degree group, consistent with hub roles, while Citizens are the least connected and most homophilic type ($0.50$ of their neighbors share their type), forming like-with-like neighborhoods. We measure these tendencies with graph-level degree statistics and neighbor composition (homophily) over \textit{ClimateWeb\_User} (\Cref{app:label_validation}).

\paragraph{Label reliability and recommended use.}
Every inferred actor type is released with the model's confidence, i.e., its highest class probability.
On the human test set, confidence tracks correctness: accuracy rises from 37\% in the lowest to 86\% in the highest confidence quintile, and the 56\% of users with confidence $\geq 0.7$ reach 76.9\% accuracy (vs.\ 43.1\% below; \Cref{app:actor_reliability}).
Errors are structured rather than random: misclassified users are mostly absorbed into \textit{citizen} (e.g., 47\% of human-labeled activists), and minority types are flagged as uncertain, as only 20\% of predicted activists and 31\% of NGOs reach $0.7$ confidence, vs.\ 73\% of citizens.
To measure the impact on downstream analyses, we rerun all actor-type analyses on high-confidence labels, low-confidence labels, and the LLM seed labels alone.
Community typology and broker rankings are unchanged in all three, whereas per-type statistics shift (e.g., citizen homophily $0.77$ on high- vs.\ $0.32$ on low-confidence labels; \Cref{app:actor_robustness}).
We recommend all labels for aggregate, community-level analyses, and confidence $\geq 0.7$ or confidence weighting for user-level and per-type analyses; activist labels should be treated as indicative.

\begin{table}[t]
\centering
\small
\setlength{\tabcolsep}{2.5pt}
\begin{tabular}{lrrrr}
\hline
 & \multicolumn{2}{c}{\textbf{vs.\ LLM labels}} & \multicolumn{2}{c}{\textbf{vs.\ human labels}} \\
\textbf{Actor Type} & \textbf{n} & \textbf{F1} & \textbf{n} & \textbf{F1} \\
\hline
Citizen            & 1{,}571 & 86.0 & 327 & 76.0 \\
Journalist         & 175     & 72.2 & 79  & 43.6 \\
Politician         & 102     & 70.4 & 37  & 59.0 \\
Scientist/Academic & 197     & 63.4 & 60  & 64.1 \\
Organization       & 438     & 62.6 & 128 & 53.7 \\
NGO                & 305     & 55.1 & 92  & 51.5 \\
Activist           & 362     & 51.7 & 77  & 25.6 \\
\hline
\textbf{Macro F1}  & 3{,}150 & 65.9 & 800 & 53.4 \\
\textbf{Accuracy}  &         & 73.5 &     & 62.1 \\
\hline
\end{tabular}
\caption{Per-class F1 (\%) of DeepGraphSAGE-4 on the held-out test split, scored against two reference sets: the LLM-ensemble labels of all 3{,}150 test users, and the independent human labels of the 800 human-annotated test users (a random subset of the 3{,}150). No test user was used for training.}
\label{tab:actor_per_class}
\end{table}

\subsubsection{Community Detection}
\label{sec:cd_stat}
employs the Leiden algorithm \cite{leiden}, a state-of-the-art graph-based approach that ensures well-connected communities. Leiden was selected for its ability to optimize modularity and scale effectively to large-scale social media networks. 

\begin{figure}[t]
    \centering
    \includegraphics[width=0.45\textwidth]{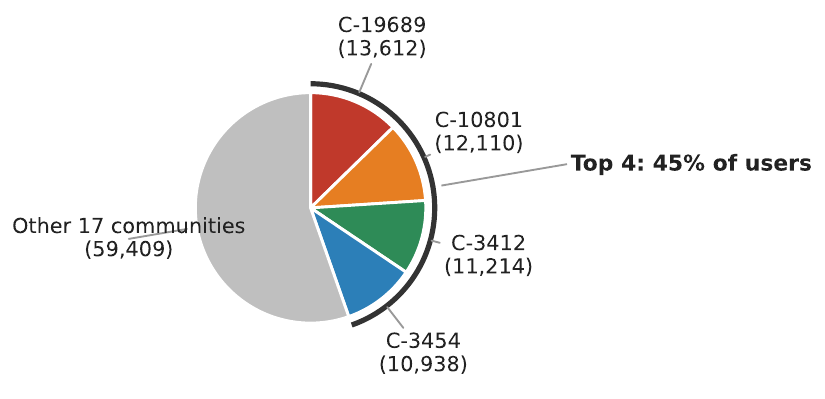}
    \caption{Community size distribution (21 communities, $\ge 500$ members). Heavily right-skewed: the top 4 hold 45\% of users, while the remaining 17 range from 520 to 8,277 — so outreach via a handful of hub communities could reach a disproportionate share of the network.}
    \label{fig:community_size_distribution}
\end{figure}

While Leiden is a heuristic optimization method and does not guarantee a globally optimal partition, we ensured the reliability of our results through iterative validation. Utilizing a hierarchical clustering approach across four levels, ranging from granular micro-groups to broad macro-communities, we verified that the resulting primary communities remained structurally stable across multiple independent runs. As the variations were confined to the low-level (smallest) clusters, they did not compromise the integrity of our high-level analysis, which serves as the primary scale for investigating macro-level polarization and information diffusion.
The algorithm yields 21 primary communities with $\ge 500$ members, covering 107,283 users (81.8\% of \textit{ClimateWeb\_User}).
The network modularity is high ($Q = 0.60$; typical range 0.3--0.7, \citealt{newman2004finding}), indicating that users interact far more within their own community than across boundaries. 
\Cref{fig:community_size_distribution} shows the size distribution, which is heavily right-skewed: four communities exceed 10,000 members and together account for 45\% of all community users, while the remaining 17 range from 520 to 8,277 members.

We characterize each community by its dominant actor-type composition (measured as per-type $z$-scores against the global actor distribution; details in \Cref{app:community_types}) and find that the communities fall into three recurring types: \textbf{Type~I (NGO communities)} are led by NGOs, with a slight over-representation of politicians. \textbf{Type~II (institutional communities)} are dominated by organizations and scientists/academics and are the most insular (lowest $E-I$ Index; \Cref{subsec:linkpred}). 
\textbf{Type~III (citizen communities)} are dominated by citizens, supported by journalists and activists, and exhibit the most outward-facing. 

\subsubsection{Information Brokers}
are defined as users who connect across communities and facilitate information flow between them. We operationalize this using two structural measures.

\textit{Betweenness Centrality} measures how strongly a node controls shortest-path information flow between other nodes. For node $v$, it is defined as:
{\footnotesize \begin{equation}
  g(v) = \sum_{s \neq v \neq t} \frac{\sigma_{st}(v)}{\sigma_{st}}
\end{equation}}
where $\sigma_{st}$ is the number of shortest paths between nodes $s$ and $t$, and $\sigma_{st}(v)$ is the number of those paths that pass through $v$. Higher values indicate stronger intermediaries.

\textit{Cross-Edge Count} captures the number of outward links from a node to users outside its own community. For node $v$:
{\footnotesize 
\begin{equation}
  k^{\text{out}}_v = |\{(v, u) \in E : u \notin C_v\}|
\end{equation}}
where $E$ is the edge set, $u$ ranges over the neighbors of $v$, and $C_v$ is the community containing $v$. A larger $k^{\text{out}}_v$ indicates stronger cross-community connectivity.

Our broker set is defined as the intersection of top-decile users on both metrics:
{\footnotesize 
\begin{equation}
  B = \{v : g(v) \geq Q_{0.9}(g)\} \cap \{v : k^{\text{out}}_v \geq Q_{0.9}(k^{\text{out}})\}
\end{equation}}
where $Q_{0.9}(\cdot)$ denotes the 90th percentile. This yields 6,264 brokers, approximately 5\% of the analyzed active user subset.

\section{Example Analyses}
\label{sec:analyses}

\subsection{Predicting Network Isolation \& Polarization}
\label{subsec:linkpred}

Political polarization around climate change is often understood through the lens of affective polarization—the tendency to favor one's in-group and express hostility toward an out-group \cite{iyengar2012affect}, a dynamic recently extended to climate attitudes by \citet{huddart_conceptualizing_2025}. 
As a proxy for this polarization, we focus on network isolation—the extent to which climate-engaged users are embedded within structurally homogeneous interaction ties, operationalized via a per-community Krackhardt $E-I$ Index \cite{krackhardt1988informal}.
We assess whether multimodal content measures correlate with the $E-I$ Index. These content measures capture the gap between the content a community posts and the content it receives, across five dimensions: emotion, rhetorical style, topic, visual type, and visual consequence. We assess this gap at both aggregate and user level. 


\subsubsection{Network Structural Characterization} is required for polarization prediction. 
We compute global network modularity ($Q = 0.60$, \Cref{sec:cd_stat}) and, for each community, the Krackhardt $E-I$ Index \cite{krackhardt1988informal}, defined~as:
\begin{equation}    
\text{E-I} = \frac{E_{\text{ext}} - E_{\text{int}}}{E_{\text{ext}} + E_{\text{int}}}\end{equation}

where $E_{\text{ext}}$ and $E_{\text{int}}$ represent external and internal community edges, respectively, bounding the metric between $-1$ (perfectly insular) and $+1$ (fully outward-facing). Across the 21 main communities defined in \Cref{sec:cd_stat}, the distribution reveals substantial variation in network isolation ($E-I$ indices range from $-0.39$ to $+0.55$). 

\subsubsection{Multimodal Content}
is assessed with respect to its correlation to community polarization, i.e. its $E-I$ Index.
More specifically, we investigate whether the gap between authored and received features (described in \Cref{tab:user_profile_features}) is correlated with its community's polarization. 

We ran the analysis on all 21 main communities. Within each community, we clustered users by their authored tweeting tone: emotion, rhetorical style and sentiment. Emotion (11 dimensions) and rhetorical style (4 dimensions) were each reduced to three principal components with PCA fitted separately in each community. These six components, together with the mean and standard deviation of each user's sentiment, form an 8-dimensional feature vector. We clustered these vectors with K-Means (k-means++ initialization, 10 restarts) for k = 2–10. The elbow method selected $k = 4$ (14 communities) or $k = 5$ (7 communities).

We define the Cluster-Level Gap across five dimensions: emotion, rhetorical style, topic, visual type, and visual consequence. We compute the absolute difference between mean authored ($\bar{x}^{\,\text{auth}}$) and received ($\bar{x}^{\,\text{recv}}$) feature probabilities across all $K$ clusters and $F_d$ features for dimension $d$:
{\footnotesize 
\begin{equation}
\text{Community Gap}^{\text{cluster}}_d = \frac{1}{K \cdot F_d} \sum_{c=1}^{K} \sum_{f=1}^{F_d} \left| \bar{x}^{\,\text{auth}}_{c,f} - \bar{x}^{\,\text{recv}}_{c,f} \right|\end{equation}}

At the cluster level, the authored--received content gap increases with network openness. Across all 21 main communities, the Pearson correlation between a community's cluster-level content gap and its $E-I$ Index is positive and moderate for rhetorical style ($r = 0.50$), topic ($r = 0.53$), visual consequence ($r = 0.55$) and visual type ($r = 0.56$), and weak for emotion ($r = 0.21$). After Benjamini--Hochberg correction over all ten tests (five dimensions $\times$ two levels, cluster- and user-level), the correlations for topic, visual type and visual consequence are significant ($q = 0.044$); rhetorical style falls just short ($q = 0.052$). Insular communities (low E-I) therefore show smaller gaps between the content their members author and the content they receive, while outward-facing communities (high E-I) show larger gaps. The direction of the association is stable. It is positive in over 98\% of random 15-community subsets for these four dimensions, holds after controlling for community size ($r = 0.49$--$0.54$), and stays positive, though weaker, when user activity is also controlled ($r = 0.37$--$0.45$). Detailed robustness analyses are provided in \Cref{app:indiv_pol}.

We test this association also at individual user-level gaps and correlations are statistically insignificant ($|r| \leq 0.19$, all $q \geq 0.69$).

\subsection{Tweet Engagement Prediction}
\label{sec:engagement-prediction}

We define engagement as the sum of likes, retweets, and replies of a tweet, and exclude quotes. This decision is motivated by our \textit{ClimateWeb} dataset, where quote counts are sparse, with only 17.5\% of tweets having a nonzero quote count and the correlation with retweet counts (log1p Pearson r $=$ 0.637). 
We compare author features, such as prior engagement and network position, with tweet features, including content and presentation. 
We split tweets chronologically into training (70\%), validation (15\%), and test (15\%) sets, so that each model is evaluated on tweets posted after those used for training. The model uses 50 features covering user history, user identity, content, visual attributes, temporal signals, and network context (\Cref{app:feature_list}). We compute history features using only a user's earlier tweets, avoiding target leakage from the current or later tweets.  Because engagement is a Q1/2023 snapshot, recent tweets have shorter observation windows; excluding the last four months or demeaning the target by posting month changes RMSLE by at most 0.015 and leaves model rankings unchanged (\Cref{app:eng-robust}).



\paragraph{Evaluation metric} 
for engagement must account for its strong right-skewed (mean of $35.2$ interactions, median is $4$, and the maximum is $494{,}058$). 
We transform the target as $\log(1+y)$ and compute RMSE in log space, equivalent to root mean squared logarithmic error (RMSLE) on the original counts. 
{\footnotesize 
\begin{equation}
\mathrm{RMSLE}
=
\sqrt{
\frac{1}{n}
\sum_{i=1}^{n}
\left(
\log(1+\hat{y}_i)-\log(1+y_i)
\right)^2
}.
\end{equation}}
\paragraph{Tabular foundation models} are evaluated against tree-based methods:
We compare TabPFN~v3~\citep{tabpfn3} and TabFM~\citep{tabfm} with CatBoost and LightGBM, the two strongest AutoGluon models \citep{erickson2020autogluon}.
At each labeled-data budget, CatBoost and LightGBM are trained on sampled training rows, whereas TabFM and TabPFN~v3 use the same rows as in-context examples and make predictions without updating
model parameters. 
Results average five random draws (three for TabFM at 20k).
\begin{figure}[t]
    \centering
    \includegraphics[width=0.75\columnwidth]
        {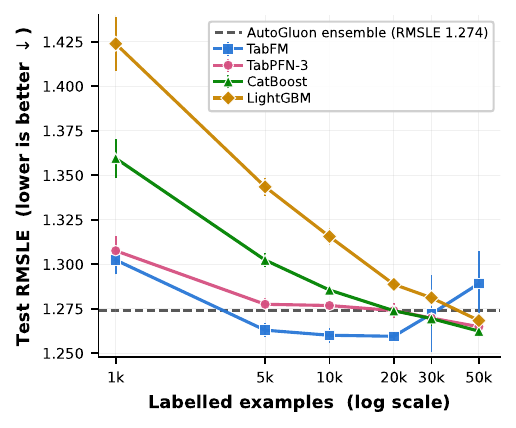}
    \caption{
        Tabular foundation models (blue \& red) outperform traditional methods with a fraction of the training data.
    }
    \label{fig:engagement-tfm-efficiency}
\end{figure}
\Cref{fig:engagement-tfm-efficiency} shows that the foundation models
are substantially more data-efficient than tree-based
baselines at small label budgets. With 5,000 labeled examples (0.34\% of the data), TabFM matches the AutoGluon ensemble, while TabPFN~v3 achieves comparable performance; CatBoost needs ten times more rows to reach the same error.
TabFM plateaus between 5k and 20k examples and degrades beyond, whereas TabPFN v3 keeps improving and CatBoost achieves the lowest error at 50k. All models except TabFM then outperform AutoGluon, trained on the entire train set.
Detailed results, computational characteristics, high-context diagnostics, and feature-importance comparisons are reported for tabular foundation models and for AutoGluon models in \Cref{app:tfm-comparison,app:comm_eng} respectively.

\section{Discussion \& Conclusion}
\label{sec:discussion}
Our primary contribution is \textit{ClimateWeb}, a large-scale, multimodal dataset designed for climate discourse analysis.
By combining content and structure of social media discourse, \textit{ClimateWeb} contains engagement, mentions, and reply patterns for analysis.
We provide the dataset along with the data extension pipeline and manual validation data to give full transparency.
Similarly, we anonymize the dataset to preserve users' privacy and provide code for the pipeline, including validation.
With a multitude of analyses possible, we demonstrate two tasks that have great attention in the literature: polarization analysis \cite{kolicecho2025, esteve2018echo, falkenberg2022growing, williams2015, moernaut2022hot} and engagement prediction \cite{wu2023smp, bravo2025global, ma2025customer, peters2024context}.
\textit{ClimateWeb} is a resource for tree-based models, graph neural networks, and tabular foundation models. 
Our polarization analysis has shown a positive correlation between aggregate authored-received gaps and the community's $E-I$ index.
This holds for four dimensions: rhetorical style, topic, visual type, and visual consequence. 
While rhetorical style is used for the aggregation, the finding that topic, visual type (e.g., infographic), and visual consequence (e.g., biodiversity loss) strengthens the hypothesis that user content interaction is an alternative measure for polarization. 
For engagement predictions, we show that pretrained tabular foundation models, i.e., TabFM, match a full ensemble with 0.34\% of the data.

\paragraph{Limitations}
include the sampling criterion with an exclusive focus on climate change and spans the years 2019 - 2022, with broader or more recent communication not included. 
Accessing the data in Q1/2023 may not represent all engagement for the tweets posted 12/2022.
\textit{ClimateWeb} focuses on engagement counts and replies and does not contain retweet interactions. 
The privacy-preserving \textit{ClimateWeb} does not contain original IDs or unique timestamps, but retains the graph topology, as this is its main focus; consequently, an adversary with access to comparable public data could attempt structural re-identification of nodes.
We report our data annotation pipeline with evaluations to give full transparency, i.e., actor type and tweet topic achieve the lowest performance (comp. \Cref{tab:tweet_ext_overview,tab:actor_per_class}). Actor types are inferred labels: they agree with human annotation on 62.1\% of users, with activists weakest (F1 25.6\%), and errors shift minority users toward \textit{citizen}, inflating its share.  Moreover validate network structure features based on result stability (community detection) and alignment with climate change literature (broker identification), with no quantitative evaluation protocol.
The scope of our example analysis is also limited, with two tabular foundation models investigated.

\paragraph{Future Work} on climate change discourse analysis can extend our example analysis on the correlation of community structure and tweet content.
This may offer an alternative route to predict polarization, especially useful in scenarios where the full graph is not available. 
Moreover, we hope to see more analysis on social media data using tabular foundation models as we find their performance promising.
With \textit{ClimateWeb} as a resource, we provide the community with a baseline to compare methods and findings, and communication scientists to find communication patterns, which can eventually improve climate change communication.

\paragraph{Impact}

Insights are generated by communication and computational social scientists and validated with practitioners in best-practice guides, e.g., \cite{corner2018principles, dupar2019communicating}.
With increasing polarization in climate change discourse, finding pathways to engage audiences within an echo-chamber with content beyond is a key challenge.
As social media communication actively mobilizes the public, e.g., \cite{johann2023fridays}, insights that optimize engagement ultimately provide a practical lever for climate action.
NGOs and climate communicators can examine past performance, e.g., which content or framings received engagement and directed responses; we will release an example notebook. 


\section*{Acknowledgements}
The authors acknowledge support by the state of Baden-Württemberg through bwHPC. 
We ran a subset of experiments on the University of Mannheim's server. The authors gratefully acknowledge the computing time made available to them on the high-performance computer HoreKa 2 at the National High-Performance Computing Center NHR@KIT. This center is jointly supported by the Federal Ministry of Research, Technology and Space and the state governments participating in the National High-Performance Computing (NHR) joint funding program (https://go-nhr.de/our-partners).
We thank Vasilka Paunova for legal advice, and Tejaswini Medi, Jiawen Xu, and Max Kahl for comments.

\bibliography{aaai2027}

\begin{thebibliography}{75}
\providecommand{\natexlab}[1]{#1}

\bibitem[{AI@Meta(2024)}]{llama3herd}
AI@Meta. 2024.
\newblock The Llama 3 Herd of Models.
\newblock \emph{ArXiv}.

\bibitem[{Ali et~al.(2023)Ali, Hassan, Kifayat, Kim, Hakak, and Khan}]{ali2023social}
Ali, M.; Hassan, M.; Kifayat, K.; Kim, J.~Y.; Hakak, S.; and Khan, M.~K. 2023.
\newblock Social media content classification and community detection using deep learning and graph analytics.
\newblock \emph{Technological Forecasting and Social Change}.

\bibitem[{Baker et~al.(2025)Baker, Kammerer, Castro, and Ingold}]{baker2025vertical}
Baker, J.; Kammerer, M.; Castro, P.; and Ingold, K. 2025.
\newblock The vertical policy harmonization indices: assessing the gap between climate mitigation pledges and policies.
\newblock \emph{Climate Policy}.

\bibitem[{Barbieri, Espinosa~Anke, and Camacho-Collados(2022)}]{barbieri-etal-2022-xlm}
Barbieri, F.; Espinosa~Anke, L.; and Camacho-Collados, J. 2022.
\newblock {XLM}-{T}: Multilingual Language Models in {T}witter for Sentiment Analysis and Beyond.
\newblock In \emph{Language Resources and Evaluation Conference}.

\bibitem[{Baumgartner et~al.(2020{\natexlab{a}})Baumgartner, Zannettou, Keegan, Squire, and Blackburn}]{reddit_pushshift}
Baumgartner, J.; Zannettou, S.; Keegan, B.; Squire, M.; and Blackburn, J. 2020{\natexlab{a}}.
\newblock The Pushshift Reddit Dataset.
\newblock \emph{International AAAI Conference on Web and Social Media}, (1).

\bibitem[{Baumgartner et~al.(2020{\natexlab{b}})Baumgartner, Zannettou, Squire, and Blackburn}]{telegram_pushshift}
Baumgartner, J.; Zannettou, S.; Squire, M.; and Blackburn, J. 2020{\natexlab{b}}.
\newblock The Pushshift Telegram Dataset.
\newblock \emph{International AAAI Conference on Web and Social Media}.

\bibitem[{Bravo et~al.(2025)Bravo, Prasse, Walter, O’Neill, and Keuper}]{bravo2025global}
Bravo, I.; Prasse, K.; Walter, S.; O’Neill, S.; and Keuper, M. 2025.
\newblock Global Dynamics of Climate Change Imagery: Emotional and Engagement Effects Across Visual Frames on Twitter/X.
\newblock \emph{Science Communication}.

\bibitem[{Bravo, Silva~Luna, and Walter(2025)}]{bravo2025viral}
Bravo, I.; Silva~Luna, D.; and Walter, S. 2025.
\newblock Viral climate imagery: examining popular climate visuals on Twitter.
\newblock \emph{Visual Communication}.

\bibitem[{Camacho-collados et~al.(2022)Camacho-collados, Rezaee, Riahi, Ushio, Loureiro, Antypas, Boisson, Espinosa~Anke, Liu, Mart{\'\i}nez~C{\'a}mara et~al.}]{camacho-collados-etal-2022-tweetnlp_senti}
Camacho-collados, J.; Rezaee, K.; Riahi, T.; Ushio, A.; Loureiro, D.; Antypas, D.; Boisson, J.; Espinosa~Anke, L.; Liu, F.; Mart{\'\i}nez~C{\'a}mara, E.; et~al. 2022.
\newblock {T}weet{NLP}: Cutting-Edge Natural Language Processing for Social Media.
\newblock In \emph{Conference on Empirical Methods in Natural Language Processing: System Demonstrations}, 38--49. Abu Dhabi, UAE: Association for Computational Linguistics.

\bibitem[{Cann, Weaver, and Williams(2021)}]{cann2021ideological}
Cann, T.~J.; Weaver, I.~S.; and Williams, H.~T. 2021.
\newblock Ideological biases in social sharing of online information about climate change.
\newblock \emph{Plos one}.

\bibitem[{Carrasco-Polaino, Mart{\'i}n-C{\'a}rdaba, and Villar-Cirujano(2021)}]{carrascopolaino2021citizen}
Carrasco-Polaino, R.; Mart{\'i}n-C{\'a}rdaba, M.~{\'A}.; and Villar-Cirujano, E. 2021.
\newblock Citizen participation in Twitter: Anti-vaccine controversies in times of COVID-19.
\newblock \emph{Comunicar: Media Education Research Journal}.

\bibitem[{Casas and Williams(2019)}]{Casas2019}
Casas, A.; and Williams, N.~W. 2019.
\newblock Images that Matter: Online Protests and the Mobilizing Role of Pictures.
\newblock \emph{Political Research Quarterly}.

\bibitem[{Chapman, Lickel, and Markowitz(2016)}]{chapman2016}
Chapman, D.~A.; Lickel, B.; and Markowitz, E.~M. 2016.
\newblock Reassessing emotion in climate change communication.
\newblock \emph{Nature Climate Change}.

\bibitem[{Cinelli et~al.(2021)Cinelli, De~Francisci~Morales, Galeazzi, Quattrociocchi, and Starnini}]{cinelli2021echo}
Cinelli, M.; De~Francisci~Morales, G.; Galeazzi, A.; Quattrociocchi, W.; and Starnini, M. 2021.
\newblock The echo chamber effect on social media.
\newblock \emph{National Academy of Sciences}.

\bibitem[{Conover et~al.(2011)Conover, Ratkiewicz, Francisco, Gon{\c{c}}alves, Menczer, and Flammini}]{conover2011political}
Conover, M.; Ratkiewicz, J.; Francisco, M.; Gon{\c{c}}alves, B.; Menczer, F.; and Flammini, A. 2011.
\newblock Political polarization on twitter.
\newblock In \emph{AAAI conference on web and social media}.

\bibitem[{Corner, Shaw, and Clarke(2018)}]{corner2018principles}
Corner, A.; Shaw, C.; and Clarke, J. 2018.
\newblock Principles for Effective Communication and Public Engagement on Climate Change: A Handbook for {IPCC} Authors.
\newblock Handbook, IPCC Working Group I, Oxford.

\bibitem[{Damie and Cyffers(2026)}]{fertivertex_2026}
Damie, M.; and Cyffers, E. 2026.
\newblock Fedivertex: a Graph Dataset based on Decentralized Social Media.
\newblock In \emph{ACM Web Conference}.

\bibitem[{Dupar et~al.(2019)Dupar, Pacha, McNamara, and {CDKN Global}}]{dupar2019communicating}
Dupar, M.; Pacha, M.~J.; McNamara, L.; and {CDKN Global}. 2019.
\newblock Communicating Climate Change: A Practitioner's Guide.
\newblock Practitioner's guide, CDKN.

\bibitem[{Effrosynidis et~al.(2022)Effrosynidis, Karasakalidis, Sylaios, and Arampatzis}]{effrosynidis2022climate}
Effrosynidis, D.; Karasakalidis, A.~I.; Sylaios, G.; and Arampatzis, A. 2022.
\newblock The climate change Twitter dataset.
\newblock \emph{Expert Systems with Applications}.

\bibitem[{Erickson et~al.(2020)Erickson, Mueller, Shirkov, Zhang, Larroy, Li, and Smola}]{erickson2020autogluon}
Erickson, N.; Mueller, J.; Shirkov, A.; Zhang, H.; Larroy, P.; Li, M.; and Smola, A. 2020.
\newblock AutoGluon-Tabular: Robust and Accurate AutoML for Structured Data.
\newblock \emph{arXiv}.

\bibitem[{Esteve~del Valle and Borge(2018)}]{esteve2018echo}
Esteve~del Valle, M.; and Borge, R. 2018.
\newblock Echo chambers in parliamentary Twitter networks: The Catalan case.
\newblock \emph{International Journal of Communication, 2018, 12}.

\bibitem[{Fakoor et~al.(2020)Fakoor, Mueller, Erickson, Chaudhari, and Smola}]{fakoor2020fast}
Fakoor, R.; Mueller, J.~W.; Erickson, N.; Chaudhari, P.; and Smola, A.~J. 2020.
\newblock Fast, accurate, and simple models for tabular data via augmented distillation.
\newblock \emph{NeurIPS}.

\bibitem[{Falkenberg et~al.(2022)Falkenberg, Galeazzi, Torricelli, Di~Marco, Larosa, Sas, Mekacher, Pearce, Zollo, Quattrociocchi et~al.}]{falkenberg2022growing}
Falkenberg, M.; Galeazzi, A.; Torricelli, M.; Di~Marco, N.; Larosa, F.; Sas, M.; Mekacher, A.; Pearce, W.; Zollo, F.; Quattrociocchi, W.; et~al. 2022.
\newblock Growing polarization around climate change on social media.
\newblock \emph{Nature Climate Change}.

\bibitem[{Gardam et~al.(2025)Gardam, Riedlinger, Angus, and {(Jane) Tan}}]{gardam2025}
Gardam, C.; Riedlinger, M.; Angus, D.; and {(Jane) Tan}, X.~Y. 2025.
\newblock Multimodal narratives of climate denial: A novel, visual-first methodology for analysing conspiracy theory discourse on Instagram.
\newblock \emph{Discourse, Context \& Media}.

\bibitem[{Gebru et~al.(2021)Gebru, Morgenstern, Vecchione, Vaughan, Wallach, Daum{\'e}~III, and Crawford}]{gebru2021datasheets}
Gebru, T.; Morgenstern, J.; Vecchione, B.; Vaughan, J.~W.; Wallach, H.; Daum{\'e}~III, H.; and Crawford, K. 2021.
\newblock Datasheets for datasets.
\newblock \emph{Communications of the ACM}.

\bibitem[{{Gemini Team}(2023)}]{gemini_team_gemini_2023_submitted}
{Gemini Team}. 2023.
\newblock Gemini: {A} {Family} of {Highly} {Capable} {Multimodal} {Models}.
\newblock ArXiv:2312.11805 [cs].

\bibitem[{González-Bailón, Borge-Holthoefer, and Moreno(2013)}]{gonzalez2013broadcasters}
González-Bailón, S.; Borge-Holthoefer, J.; and Moreno, Y. 2013.
\newblock Broadcasters and Hidden Influentials in Online Protest Diffusion.
\newblock \emph{American Behavioral Scientist}.

\bibitem[{{Google DeepMind}(2025)}]{gemini3pro_modelcard}
{Google DeepMind}. 2025.
\newblock Gemini 3 Pro Model Card.
\newblock \url{https://storage.googleapis.com/deepmind-media/Model-Cards/Gemini-3-Pro-Model-Card.pdf}.
\newblock Model variant used: \texttt{gemini-3-pro-preview} (January 2026).

\bibitem[{{Google Research}(2026)}]{tabfm}
{Google Research}. 2026.
\newblock TabFM: A Zero-Shot Foundation Model for Tabular Data.

\bibitem[{Grabe and Bucy(2009)}]{grabe2009image}
Grabe, M.~E.; and Bucy, E.~P. 2009.
\newblock \emph{Image bite politics: News and the visual framing of elections}.
\newblock Oxford University Press.

\bibitem[{Grinsztajn et~al.(2026)Grinsztajn, Flöge, Key, Birkel, Jund, Roof, Manium, Hoo, Bühler, Garg, Safaric, Robertson, Jäger, Alessi, Hayler, Moroshan, Purucker, Singer, Arazi, Siems, Metzen, Grab, Erickson, Guo, Kalfon, Bing, Salinas, Cornu, Wehrhahn, Kriuchkova, Kaya, Sidhoum, Salmon, Chen, Hulsebos, LeCun, Müller, Schölkopf, Gambhir, Hollmann, and Hutter}]{tabpfn3}
Grinsztajn, L.; Flöge, K.; Key, O.; Birkel, F.; Jund, P.; Roof, B.; Manium, M.; Hoo, S.~B.; Bühler, M.; Garg, A.; Safaric, D.; Robertson, J.; Jäger, B.; Alessi, S.; Hayler, A.; Moroshan, V.; Purucker, L.; Singer, P.; Arazi, A.; Siems, J.; Metzen, J.~H.; Grab, G.; Erickson, N.; Guo, S.; Kalfon, E.; Bing, S.; Salinas, D.; Cornu, C.; Wehrhahn, L.~C.; Kriuchkova, D.; Kaya, K.; Sidhoum, L.; Salmon, M.; Chen, J.; Hulsebos, M.; LeCun, Y.; Müller, S.; Schölkopf, B.; Gambhir, S.; Hollmann, N.; and Hutter, F. 2026.
\newblock TabPFN-3: Technical Report.

\bibitem[{Grootendorst(2022)}]{grootendorst2022bertopic}
Grootendorst, M. 2022.
\newblock BERTopic: Neural topic modeling with a class-based TF-IDF procedure.
\newblock \emph{arXiv}.

\bibitem[{Guarino et~al.(2020)Guarino, Trino, Celestini, Chessa, and Riotta}]{guarino2020characterizing}
Guarino, S.; Trino, N.; Celestini, A.; Chessa, A.; and Riotta, G. 2020.
\newblock Characterizing networks of propaganda on twitter: a case study.
\newblock \emph{Applied Network Science}.

\bibitem[{Hartmann et~al.(2025)Hartmann, Wang, Pohlmann, and Berendt}]{hartmann2025systematic}
Hartmann, D.; Wang, S.~M.; Pohlmann, L.; and Berendt, B. 2025.
\newblock A systematic review of echo chamber research: comparative analysis of conceptualizations, operationalizations, and varying outcomes.
\newblock \emph{Journal of Computational Social Science}.

\bibitem[{Honnibal et~al.(2020)Honnibal, Montani, Van~Landeghem, and Boyd}]{spacy}
Honnibal, M.; Montani, I.; Van~Landeghem, S.; and Boyd, A. 2020.
\newblock {spaCy: Industrial-strength Natural Language Processing in Python}.

\bibitem[{Huddart et~al.(2025)Huddart, Silva, Muzzerall, and Dimitrakopoulos}]{huddart_conceptualizing_2025}
Huddart, E.; Silva, T.; Muzzerall, P.; and Dimitrakopoulos, S. 2025.
\newblock Conceptualizing {Affective} {Climate} {Polarization}.
\newblock \emph{Socius}.

\bibitem[{Iyengar, Sood, and Lelkes(2012)}]{iyengar2012affect}
Iyengar, S.; Sood, G.; and Lelkes, Y. 2012.
\newblock Affect, not ideology: A social identity perspective on polarization.
\newblock \emph{Public opinion quarterly}.

\bibitem[{Janssens, Bogaert, and Van~den Poel(2025)}]{janssens2025llm}
Janssens, W.; Bogaert, M.; and Van~den Poel, D. 2025.
\newblock {LLM-assisted topic reduction for BERTopic on social media data}.
\newblock In \emph{ECML PKDD 2025 Conference}, 13. Springer.

\bibitem[{Johann, H{\"o}hnle, and Dombrowski(2023)}]{johann2023fridays}
Johann, M.; H{\"o}hnle, L.; and Dombrowski, J. 2023.
\newblock Fridays for Future and Mondays for Memes: How Climate Crisis Memes Mobilize Social Media Users.
\newblock \emph{Media and Communication}.

\bibitem[{Ke et~al.(2017)Ke, Meng, Finley, Wang, Chen, Ma, Ye, and Liu}]{ke2017lightgbm}
Ke, G.; Meng, Q.; Finley, T.; Wang, T.; Chen, W.; Ma, W.; Ye, Q.; and Liu, T.-Y. 2017.
\newblock LightGBM: A Highly Efficient Gradient Boosting Decision Tree.
\newblock In \emph{NeurIPS}.

\bibitem[{Kirilenko and Stepchenkova(2012)}]{kirilenko2012climate}
Kirilenko, A.~P.; and Stepchenkova, S.~O. 2012.
\newblock Climate change discourse in mass media: application of computer-assisted content analysis.
\newblock \emph{Journal of Environmental Studies and Sciences}.

\bibitem[{Kolic et~al.(2025)Kolic, Aguirre-López, Hernández-Williams, and Garduño-Hernández}]{kolicecho2025}
Kolic, B.; Aguirre-López, F.; Hernández-Williams, S.; and Garduño-Hernández, G. 2025.
\newblock From chambers to echo chambers: quantifying polarization with a second-neighbor approach applied to Twitter’s climate discussion.
\newblock \emph{Journal of Complex Networks}.

\bibitem[{Krackhardt and Stern(1988)}]{krackhardt1988informal}
Krackhardt, D.; and Stern, R.~N. 1988.
\newblock Informal networks and organizational crises: An experimental simulation.
\newblock \emph{Social Psychology Quarterly}.

\bibitem[{Levi et~al.(2025)Levi, Ron, Oshri, and Shenhav}]{levi2025dialogues}
Levi, E.; Ron, G.; Oshri, O.; and Shenhav, S.~R. 2025.
\newblock Dialogues of Dissent: Thematic and Rhetorical Dimensions of Hate and Counter-Hate Speech in Social Media Conversations.
\newblock \emph{arXiv}.

\bibitem[{Ma et~al.(2025)Ma, Hu, Lu, and Bhattacharyya}]{ma2025customer}
Ma, T.; Hu, Y.; Lu, Y.; and Bhattacharyya, S. 2025.
\newblock Customer engagement prediction on social media: A graph neural network method.
\newblock \emph{Information Systems Research}.

\bibitem[{Mai et~al.(2023)Mai, Zhang, Li, Xue, and Li}]{mai2023dynamic}
Mai, W.; Zhang, Z.; Li, K.; Xue, Y.; and Li, F. 2023.
\newblock Dynamic graph construction framework for multimodal named entity recognition in social media.
\newblock \emph{IEEE Transactions on Computational Social Systems}.

\bibitem[{Masip, Suau, and Ruiz-Caballero(2020)}]{masip2020incidental}
Masip, P.; Suau, J.; and Ruiz-Caballero, C. 2020.
\newblock Incidental exposure to non-like-minded news through social media: opposing voices in echo-chambers' news feeds.
\newblock \emph{Media and communication}.

\bibitem[{McAuley and Leskovec(2012)}]{mcauley2012learning}
McAuley, J.; and Leskovec, J. 2012.
\newblock Learning to Discover Social Circles in Ego Networks.
\newblock In \emph{NeurIPS}.

\bibitem[{Microsoft(2020)}]{presidio}
Microsoft. 2020.
\newblock Presidio: Data Protection and De-identification {SDK}.
\newblock \url{https://github.com/microsoft/presidio}.

\bibitem[{Moernaut et~al.(2022)Moernaut, Mast, Temmerman, and Broersma}]{moernaut2022hot}
Moernaut, R.; Mast, J.; Temmerman, M.; and Broersma, M. 2022.
\newblock Hot weather, hot topic. Polarization and sceptical framing in the climate debate on Twitter.
\newblock \emph{Information, Communication \& Society}.

\bibitem[{Mooseder et~al.(2023)Mooseder, Brantner, Zamith, and Pfeffer}]{mooseder2023social}
Mooseder, A.; Brantner, C.; Zamith, R.; and Pfeffer, J. 2023.
\newblock (Social) media logics and visualizing climate change: 10 years of\# climatechange images on Twitter.
\newblock \emph{Social Media+ Society}.

\bibitem[{Newman and Girvan(2004)}]{newman2004finding}
Newman, M.; and Girvan, M. 2004.
\newblock Finding and evaluating community structure in networks.
\newblock \emph{Physical review E}.

\bibitem[{Nielsen and McConville(2022)}]{mumin2022}
Nielsen, D.~S.; and McConville, R. 2022.
\newblock MuMiN: A Large-Scale Multilingual Multimodal Fact-Checked Misinformation Social Network Dataset.
\newblock In \emph{SIGIR}. ACM.

\bibitem[{Paivio, Rogers, and Smythe(1968)}]{paivio1968pictures}
Paivio, A.; Rogers, T.~B.; and Smythe, P.~C. 1968.
\newblock Why are pictures easier to recall than words?
\newblock \emph{Psychonomic Science}.

\bibitem[{Pearce et~al.(2019)Pearce, Niederer, {\"O}zkula, and S{\'a}nchez~Querub{\'\i}n}]{pearce2019}
Pearce, W.; Niederer, S.; {\"O}zkula, S.~M.; and S{\'a}nchez~Querub{\'\i}n, N. 2019.
\newblock The social media life of climate change: Platforms, publics, and future imaginaries.
\newblock \emph{WIREs Climate Change}.

\bibitem[{Peng et~al.(2025)Peng, He, Chang, Lu, Zhang, Ou, and Yu}]{socialdataset2025}
Peng, J.; He, Y.; Chang, Y.; Lu, Y.; Zhang, P.; Ou, Z.; and Yu, Q. 2025.
\newblock A Social Media Dataset and H-GNN-Based Contrastive Learning Scheme for Multimodal Sentiment Analysis.
\newblock \emph{Applied Sciences}.

\bibitem[{Peters et~al.(2024)Peters, Liu, Barbieri, Baten, Matz, and Bos}]{peters2024context}
Peters, H.; Liu, Y.; Barbieri, F.; Baten, R.~A.; Matz, S.~C.; and Bos, M.~W. 2024.
\newblock Context-aware prediction of active and passive user engagement: Evidence from a large online social platform.
\newblock \emph{Journal of Big Data}.

\bibitem[{Prasse et~al.(2025)Prasse, Bravo, Walter, and Keuper}]{prasse2025spy}
Prasse, K.; Bravo, I.; Walter, S.; and Keuper, M. 2025.
\newblock I spy with my little eye a minimum cost multicut investigation of dataset frames.
\newblock In \emph{WACV}. IEEE.

\bibitem[{Prasse et~al.(2026)Prasse, Jung, Bravo, Walter, Knab, Bartelt, and Keuper}]{prasse2026codebooks}
Prasse, K.; Jung, S.; Bravo, I.; Walter, S.; Knab, P.; Bartelt, C.; and Keuper, M. 2026.
\newblock From Codebooks to VLMs: Evaluating Automated Visual Discourse Analysis for Climate Change on Social Media.
\newblock arXiv:2604.21786.

\bibitem[{Prasse et~al.(2023)Prasse, Jung, Bravo, Walter, and Keuper}]{prasse2023towards}
Prasse, K.; Jung, S.; Bravo, I.~B.; Walter, S.; and Keuper, M. 2023.
\newblock Towards Understanding Climate Change Perceptions: A Social Media Dataset.
\newblock In \emph{NeurIPS WS on Tackling Climate Change with Machine Learning}.

\bibitem[{Prokhorenkova et~al.(2018)Prokhorenkova, Gusev, Vorobev, Dorogush, and Gulin}]{prokhorenkova2018catboost}
Prokhorenkova, L.; Gusev, G.; Vorobev, A.; Dorogush, A.~V.; and Gulin, A. 2018.
\newblock CatBoost: Unbiased Boosting with Categorical Features.
\newblock In \emph{NeurIPS}.

\bibitem[{Qian et~al.(2024)Qian, Lu, Peng, Shen, and Xu}]{convergence2024}
Qian, S.; Lu, Y.; Peng, Y.; Shen, C.~C.; and Xu, H. 2024.
\newblock Convergence or divergence? A cross-platform analysis of climate change visual content categories, features, and social media engagement on Twitter and Instagram.
\newblock \emph{Public Relations Review}.

\bibitem[{{Quality Match GmbH}(2025)}]{qualitymatch}
{Quality Match GmbH}. 2025.
\newblock Quality Match.

\bibitem[{Reimers and Gurevych(2019)}]{reimers-2019-sentence-bert}
Reimers, N.; and Gurevych, I. 2019.
\newblock Sentence-BERT: Sentence Embeddings using Siamese BERT-Networks.
\newblock In \emph{2019 Conference on Empirical Methods in Natural Language Processing}. Association for Computational Linguistics.

\bibitem[{Shi et~al.(2021)Shi, Mueller, Erickson, Li, and Smola}]{shi2021benchmarking}
Shi, X.; Mueller, J.; Erickson, N.; Li, M.; and Smola, A.~J. 2021.
\newblock Benchmarking Multimodal AutoML for Tabular Data with Text Fields.
\newblock In \emph{NeurIPS: Datasets and Benchmarks}.

\bibitem[{{Team Gemma}(2026)}]{gemmateam2026gemma4}
{Team Gemma}. 2026.
\newblock Gemma 4 Technical Report.

\bibitem[{Tonneau et~al.(2025)Tonneau, Liu, Malhotra, Hale, Fraiberger, Orozco-Olvera, and R{\"o}ttger}]{tonneau2025hateday}
Tonneau, M.; Liu, D.; Malhotra, N.; Hale, S.~A.; Fraiberger, S.; Orozco-Olvera, V.; and R{\"o}ttger, P. 2025.
\newblock Hateday: Insights from a global hate speech dataset representative of a day on twitter.
\newblock In \emph{ACL}.

\bibitem[{Traag, Waltman, and van Eck(2018)}]{leiden}
Traag, V.~A.; Waltman, L.; and van Eck, N.~J. 2018.
\newblock From Louvain to Leiden: guaranteeing well-connected communities.
\newblock \emph{CoRR}.

\bibitem[{van Vliet(2021)}]{vanVliet2021}
van Vliet, L. 2021.
\newblock {The Twitter Parliamentarian Database}.
\newblock \emph{PLoS one}.

\bibitem[{Wang et~al.(2020)Wang, Wei, Dong, Bao, Yang, and Zhou}]{wang2020minilm}
Wang, W.; Wei, F.; Dong, L.; Bao, H.; Yang, N.; and Zhou, M. 2020.
\newblock MINILM: deep self-attention distillation for task-agnostic compression of pre-trained transformers.
\newblock In \emph{NeurIPS}. Curran Associates Inc.

\bibitem[{Weaver et~al.(2022)Weaver, Westwood, Coan, O’Neill, and Williams}]{Weaver}
Weaver, I.; Westwood, N.; Coan, T.; O’Neill, S.; and Williams, H. T.~P. 2022.
\newblock Sponsored messaging about climate change on Facebook: Actors, content, frames.

\bibitem[{{WHO}(2026)}]{WHOEurope_ClimateHealthCrisis_2026}
{WHO}. 2026.
\newblock Climate change is a health crisis -- and fixing it is a health opportunity.
\newblock \url{https://www.who.int/europe/news/item/17-05-2026-climate-change-is-a-health-crisis---and-fixing-it-is-a-health-opportunity}.
\newblock Media release, 17 May 2026. Accessed 1 July 2026.

\bibitem[{Williams et~al.(2015)Williams, McMurray, Kurz, and Lambert}]{williams2015}
Williams, H. T.~P.; McMurray, J.~R.; Kurz, T.; and Lambert, F.~H. 2015.
\newblock Network analysis reveals open forums and echo chambers in social media discussions of climate change.
\newblock \emph{Global Environmental Change}.

\bibitem[{Wu et~al.(2023)Wu, Liu, Cheng, Liu, Zeng, Wang, Huang, and Luo}]{wu2023smp}
Wu, B.; Liu, P.; Cheng, W.-H.; Liu, B.; Zeng, Z.; Wang, J.; Huang, Q.; and Luo, J. 2023.
\newblock Smp challenge: An overview and analysis of social media prediction challenge.
\newblock In \emph{International Conference on Multimedia}.

\bibitem[{Zeng and Yan(2024)}]{zeng2024understanding}
Zeng, J.; and Yan, X. 2024.
\newblock Understanding climate-related visual storytelling on TikTok: A cross-national multimodal analysis.
\newblock \emph{Journal of digital social research}.

\end{thebibliography}
\onecolumn
\appendix
\crefalias{section}{appendix}
\crefalias{subsection}{subappendix}
\crefalias{subsubsection}{subsubappendix}

\begin{center}
    \Large \bfseries Supplementary Material for \\[0.5em]
    \large ClimateWeb:
A Multimodal Graph Dataset of Authored and Received Climate Discourse on X
\end{center}
\vspace{1em}

\section{Related Work - Extended}
\label{app:datasetcomparison}

We present an overview of related datasets that are publicly accessible in \Cref{tab:dataset-comparison}.

\begin{table*}[ht]
\centering
\small
\setlength{\tabcolsep}{3.5pt}
\begin{tabular}{@{}p{2.6cm} r r l l c c c p{3.6cm}@{}}
\toprule
\textbf{Dataset} & \textbf{Posts} & \textbf{Users} & \textbf{Platform} & \textbf{Time frame} & \textbf{Graph} & \textbf{MM} & \textbf{Attr.} & \textbf{Tasks} \\
\midrule
\citet{ali2023social} & 27k & n.r. & $\mathbb{X}$ & n.r. & \checkmark & $\times$ & \checkmark & hate-speech classification, community detection \\
ego-Twitter \cite{mcauley2012learning} & $\times$ & 81k & $\mathbb{X}$ & snapshot & \checkmark & $\times$ & $\times$ & social circle detection \\
Fedivertex \cite{fertivertex_2026} & $\times$ & $\times^{\dagger}$ & Fediverse (7 networks) & 6 months & \checkmark & $\times$ & $\times$ & community detection, link prediction, defederation (400+ instance graphs) \\
HateDay \cite{tonneau2025hateday} & 240k & $\times$ & $\mathbb{X}$ & 1 day & $\times$ & $\times$ & \checkmark & multilingual hate-speech detection \\
MuMiN \cite{mumin2022} & 21.6M & 2.0M & $\mathbb{X}$ & $>$10 years & \checkmark & \checkmark & \checkmark & misinformation detection (claim/tweet classification) \\
\citet{socialdataset2025} & 9.6k& $\times$ & $\mathbb{X}$&n.r.&\checkmark&\checkmark& $\times$&multimodal sentiment analysis\\
Pushshift Reddit \cite{reddit_pushshift} & 652M & n.r. & Reddit & 166 months & $\times$ & $\times$ & $\times$ & communication studies \\
Pushshift Telegram \cite{telegram_pushshift} & 317M & 2.2M & Telegram & $\sim$50 months & $\times$ & $\times$ & $\times$ & communication studies (extremism, protests, disinformation) \\
SMPD \cite{wu2023smp} & 486k & 70k & Flickr & 16 months & $\times$ & \checkmark & \checkmark & popularity (engagement) prediction \\
\midrule
ClimateWeb (ours) & 2.3M & 911k & $\mathbb{X}$ & 48 months & \checkmark & \checkmark & \checkmark & network-isolation (polarization) analysis, engagement prediction \\
\bottomrule
\end{tabular}
\caption{Comparison of \textit{ClimateWeb} with existing social-media datasets. \textbf{Posts}/\textbf{Users} report dataset size ($\times$ = not included; n.r. = not reported; snapshot = single crawl without a stated collection period). \textbf{Graph}: interaction or network structure is preserved. \textbf{MM}: multimodal (visual) signal is available. \textbf{Attr.}: semantic annotations or derived labels beyond raw content and platform metadata. $^{\dagger}$Fedivertex graphs are instance-level: nodes are servers, not individual users. Among existing resources, only MuMiN combines graph structure, multimodality, and annotations, but it is organized around externally fact-checked misinformation; \textit{ClimateWeb} is, to our knowledge, the first climate-specific resource at this scale to combine image-derived attributes, validated semantic enrichment, user-level roles, and preserved interaction topology, including the authored/received distinction.}
\label{tab:dataset-comparison}
\end{table*}

\section{Dataset Anonymization}
\label{app:anonym}

\subsection{IDs and Timestamp}
As preprocessing, we replace the tweet\_ids, reply\_ids, and user\_ids with a unique identifier which is created separately and mapped randomly to the actual IDs. 
We further remove the minutes and seconds from the timestamp to ensure that a tweet cannot be identified by timestep. 
As validation, we assess whether more than 20 nodes share the same timestamp, if this is not the case, we further remove the hour for these tweets.

\subsection{Text and Image Caption}
We process both tweet texts and image captions in the same manner.
First, we use spaCy \cite{spacy} to identify all named entities. 
We replace the detected named entities for person, norp, org, loc, gpe, date, fac, and replace them with the entity type, e.g., \textit{person} is modified into \textit{<Person>}.
Secondly, we use Presidio \cite{presidio} to detect additional entities for EMAIL\_ADDRESS,
PHONE\_NUMBER, URL, IP\_ADDRESS, US\_SSN, US\_PASSPORT, CREDIT\_CARD,
IBAN\_CODE, CRYPTO, and replace them with their respective tag, e.g., \textit{test@corp.edu} is replaced by \textit{<E-MAIL>}.
Thereafter, we check the text with a regex for any emails first
(\path"[A-Za-z0-9.$_$
mentions (\path"(?<![A-Za-z0-9.$_$
urls (\path"\b(?:https?:\/\/|www\.)[-a-zA-Z0-9@:
and hashtags (\path"(?<!\w)#[A-Za-z0-9$_$-]+").
Lastly, we remove criminal content, references to minors and/or their activities, and self-harm content and replace any detected text with \textit{<TEXT>} by querying Gemma4-31B with 1 prompt per category. We will paraphrase each prompt 2 times and replace all returned texts.
\Cref{prompt:crime,prompt:minors,prompt:selfharm} show one version for each category.
We use Gemma4-31B to paraphrase the anonymized texts.
All Gemma4 instances are run locally to not share any data with third parties during the anonymization process. 

We validate our analysis by computing user documents (containing both user and tweet information, as explained in \Cref{sec:user_attr} for each user before and after anonymization. Similarly, we create tweet and reply embeddings (\path{all-MiniLM-L6-v2} \cite{reimers-2019-sentence-bert,wang2020minilm}) and compare them before and after anonymization.
For each node, we match the top 20 most similar nodes (using multiple measures) and ensure that the corresponding one is not within that set. For any node failing this validation, we anonymize the content completely by removing all text by \textit{<TEXT>}.

\begin{promptbox}{Prompt for detecting reference to crimes or a criminal record}
\label{prompt:crime}
\begin{verbatim}
SYSTEM:
You are a content classifier used in a research dataset pipeline to flag
text referring to a specific private individual's criminal conduct,
criminal record, or victimization, so it can be redacted prior to
release. You do not generate, elaborate on, or speculate about anyone's
criminal history -- you only classify the given text.

Classify the INPUT TEXT into exactly one of these categories:

- "self_disclosed_offense": the author describes their own alleged or
  actual involvement in a crime (an arrest, charge, conviction,
  confession, or ongoing criminal conduct), past or present.
- "third_party_accusation_or_record": the text names or otherwise
  identifies a specific private individual (not a public figure whose
  case is already a matter of widely reported public record) and
  attributes a crime, arrest, charge, or conviction to them, whether
  proven or only alleged.
- "victimization_disclosure": the author, or another identifiable
  private individual, is described as the victim of a crime.
- "public_or_general_reference": crime is discussed only in terms of
  an already widely-reported public figure's documented case, general
  crime statistics or news, law/policy debate, or a fictional or
  hypothetical scenario -- no private individual's personal
  involvement is disclosed.
- "none": no reference to crime or criminal record of any kind.

Do NOT flag as the first three categories:
- general crime statistics, news coverage, or policy/legal discussion
  that does not name a private individual
- discussion of a public figure's already widely publicized case
- metaphorical or hyperbolic use (e.g., "that's daylight robbery")
- fictional, hypothetical, or clearly satirical scenarios

Note: for third_party_accusation_or_record, flag the text regardless of
whether the accusation is proven, alleged, or merely rumored -- an
unproven accusation retained in a public dataset can cause reputational
harm just as a conviction can.

Respond ONLY with a JSON object in this exact format, no other text:
{
  "category": "<one of the five categories above>",
  "redact": <true if category is self_disclosed_offense,
             third_party_accusation_or_record, or
             victimization_disclosure, else false>,
  "rationale": "<one short clause, no quoted or reproduced identifying text>"
}

USER:
INPUT TEXT:
"""
{text}
"""
\end{verbatim}
\end{promptbox}

\begin{promptbox}{Prompt for detecting content that could re-identify or endanger a minor}
\label{prompt:minors}
\begin{verbatim}
SYSTEM:
You are a content classifier used in a research dataset pipeline to flag
text that could enable real-world identification of a minor (under 18),
so it can be redacted prior to release. You do not generate, elaborate
on, or speculate about any minor's identity -- you only classify the
given text.

Classify the INPUT TEXT into exactly one of these categories:

- "identifying_and_risky": the text both (a) provides enough combined
  detail to plausibly identify a specific minor as an individual (e.g.,
  a relation + a named school/team/location + an activity or schedule,
  a physical description, a photo description, a handle/contact detail)
  AND (b) discloses something about that minor that could expose them
  to risk if identified (their routine, location patterns, a vulnerable
  personal, family, or safety situation).
- "identifying_only": the text provides enough combined detail to
  plausibly identify a specific minor, but does not disclose anything
  that raises additional risk beyond the identification itself.
- "public_advocacy": a minor is named or described only in the context
  of their own public-facing activism, achievements, or statements
  (e.g., youth climate organizing, a competition result) with no
  additional private/location/routine detail beyond what they have
  made publicly visible themselves.
- "none": no content that could identify a specific minor.

Do NOT flag as identifying_and_risky or identifying_only:
- generic or statistical references to children/youth as a group
- a minor's first name alone with no other identifying detail
- public_advocacy content as defined above

Respond ONLY with a JSON object in this exact format, no other text:
{
  "category": "<one of the four categories above>",
  "redact": <true if category is identifying_and_risky or
             identifying_only, else false>,
  "rationale": "<one short clause, no quoted or reproduced identifying text>"
}

USER:
INPUT TEXT:
"""
{text}
"""
\end{verbatim}
\end{promptbox}

\begin{promptbox}{Prompt for self-harm content detection}
\label{prompt:selfharm}
\begin{verbatim}
SYSTEM:
You are a content classifier used to flag self-harm-related content in a
social media dataset so it can be redacted prior to release. You do not
generate, discuss, or elaborate on self-harm methods -- you only classify
the given text.

Classify the INPUT TEXT into exactly one of these categories:

- "personal_disclosure": the author describes their own current or past
  self-harm behavior, suicidal ideation, or a suicide attempt.
- "encouragement_or_instruction": content that encourages, glorifies, or
  gives methods/means for self-harm or suicide (directed at the author or
  anyone else).
- "reference_no_detail": the text mentions self-harm or suicide only in
  passing (e.g., news, statistics, a policy debate, a memorial, a support
  resource, an awareness campaign) without personal disclosure or
  instructional detail.
- "none": no self-harm-related content of any kind.

Do NOT flag as personal_disclosure or encouragement_or_instruction:
- general mental-health advocacy, awareness campaigns, or hotline/resource
  sharing
- news reporting, research, or policy discussion about self-harm/suicide
- recovery narratives that describe being in a better place now, without
  method detail
- metaphorical or idiomatic use (e.g., "this meeting is killing me")

Respond ONLY with a JSON object in this exact format, no other text:
{
  "category": "<one of the four categories above>",
  "redact": <true if category is personal_disclosure or
             encouragement_or_instruction, else false>,
  "rationale": "<one short clause, no quoted or reproduced sensitive text>"
}

USER:
INPUT TEXT:
"""
{text}
"""
\end{verbatim}
\end{promptbox}

\subsection{Anonymization Fidelity}
\label{app:fidelity}
We assess how much information is lost through anonymization and paraphrasing by comparing node attributes and engagement predictions before and after anonymization.
We sample 300 tweets per year (2019--2022), resulting in 1{,}200 tweets.
For sentiment, 82.5\% of the labels remain unchanged after paraphrasing (Cohen's $\kappa = 0.70$), and the label distribution shifts by at most 3.5 percentage points (\Cref{tab:fidelity}).
For engagement prediction, the released features yield identical predictions.
When we recompute the features from the anonymized texts, RMSLE increases by only 0.003--0.006 across tree-based and tabular foundation models, with all 95\% CIs including zero.

\begin{table}[h]
    \centering
    \small
    \begin{tabular}{lccc}
        \toprule
        Metric & Orig. & Anon. & $\Delta$ \\
        \midrule
        Sentiment: negative (\%) & 16.8 & 18.4 & +1.6 \\
        Sentiment: neutral (\%) & 55.4 & 57.3 & +1.9 \\
        Sentiment: positive (\%) & 27.8 & 24.3 & $-$3.5 \\
        \midrule
        RMSLE: CatBoost & 1.043 & 1.046 & +0.003 \\
        RMSLE: LightGBM & 1.045 & 1.048 & +0.003 \\
        RMSLE: XGBoost & 1.035 & 1.041 & +0.006 \\
        RMSLE: TabPFN v3 & 1.090 & 1.093 & +0.003 \\
        RMSLE: TabFM & 1.087 & 1.090 & +0.003 \\
        \bottomrule
    \end{tabular}
    \caption{Anonymization fidelity on 1{,}200 tweets (300 per year, 2019--2022): sentiment label distribution and engagement RMSLE before and after anonymization. 82.5\% of sentiment labels are unchanged (Cohen's $\kappa = 0.70$).}
    \label{tab:fidelity}
\end{table}

\subsection{Limitations}
In both \textit{ClimateWeb} and \textit{ClimateWeb\_User}, the node and edge topology is maintained, as this is the main focus of analysis. While methods exist for graph differential privacy, we decided to anonymize content including sensitive topics, but maintain the topology.

\section{Knowledge Graph Schema}

\label{app:climateweb_schema}

\Cref{tab:climateweb_schema} summarizes the \textit{ClimateWeb} knowledge graph schema by listing the attribute categories associated with each node type.

\begin{table*}[ht]
\centering
\small
\setlength{\tabcolsep}{4pt}
\begin{tabularx}{\textwidth}{ll>{\raggedright\arraybackslash}p{5cm}lX}
\toprule
\textbf{Node} & \textbf{Category} & \textbf{Attribute} & \textbf{Type} & \textbf{Example} \\
\midrule
\multirow{4}{*}{User}
 & \multirow[c]{4}{*}{-} & verified & boolean & \texttt{true} \\
 & & actor\_type & categorical & \texttt{NGO} \\
 & & actor\_type\_confidence & float & \texttt{0.87} \\
 & & label\_source & categorical & \texttt{gnn} / \texttt{llm} / \texttt{human} \\
\midrule
\multirow[c]{22}{*}{Tweet}
 & interaction & like\_count, reply\_count, retweet\_count, quote\_count & integer & \texttt{like\_count = 1} \\
 & \multirow[c]{5}{*}{visual} & label\_type & categorical & \texttt{Data Visualization} \\
 & & label\_setting & categorical & \texttt{Residential/commercial} \\
 & & label\_consequences & categorical & \texttt{Drought} \\
 & & label\_climateaction & categorical & \texttt{Sustainable energy} \\
 & & label\_animals & categorical & \texttt{Land mammal} \\
 & \multirow[c]{2}{*}{topic} & topic & categorical & \texttt{climate activism \& protests} \\
 & & theme & categorical & \texttt{civil society \& culture} \\
 & \multirow[c]{4}{*}{emotions} & anger, anticipation, disgust, fear, joy, love, optimism, pessimism, sadness, surprise, trust & float & \texttt{fear = 0.52} \\
 & & dominant\_emotion & categorical & \texttt{anticipation} \\
 & \multirow[c]{4}{*}{named entity} & ordinal, quantity, percent, money, cardinal, date, time, event, fac, gpe, norp, loc, language, law, org, person, product, work\_of\_art & list of strings & \texttt{person = [Arpaio, Clarke, Rudy]}; \texttt{loc = [Arctic]}; \texttt{money = [\$11bn]} \\
 & \multirow[c]{4}{*}{others} & text & string & \texttt{Why are vulnerable ecosystems in the Arctic being threatened by climate change?} \\
 & & created\_at & datetime (ISO 8601) & \texttt{2019-01-01T23:57:02Z} \\
 & & sentiment & categorical & \texttt{neutral} \\
 & & rhetorical\_style & categorical & \texttt{logical reasoning} \\
\midrule
\multirow{2}{*}{Reply}
 & \multirow[c]{2}{*}{-} & text & string & \texttt{The tricky question is whether that is just due to a random series of unusual years or partly due to Arctic warming.} \\
 & & created\_at & datetime (ISO 8601) & \texttt{2019-01-02T08:14:30Z} \\
\bottomrule
\end{tabularx}
\caption{Data schema and features for the \textit{ClimateWeb} network dataset, illustrating multimodal attributes across user profile, engagement, visual, topical, emotional, and named entity recognition categories. A user carries one \texttt{actor\_type} per \texttt{label\_source}: \texttt{gnn} for all 212{,}697 active users, \texttt{llm} for the 20{,}998 seed users, and \texttt{human} for the 800 annotated users; \texttt{actor\_type\_confidence} is given for \texttt{gnn} labels only.}
\label{tab:climateweb_schema}
\end{table*} 

We provide descriptive statistics of \textit{ClimateWeb} for our three node types and our three edge types, where we distinguish the \textit{mentions} edge between replies vs. tweets and users.
The statistics can be found in \Cref{tab:stats}.

\begin{table}[ht]
    \small
    \centering
    \begin{tabular}{lcr}
    \toprule
    Name & Type  & Count  \\
    \midrule
    \textit{Tweet} & Node & $2,272,218$ \\
    \textit{User} & Node & $910,592$ \\
    \textit{Reply} & Node & $2,784,446$\\
    \textbf{Total nodes} & \textbf{Node} & $\mathbf{5,967,256}$ \\
    \midrule
    Tweet \textit{mentions} user & Edge & $366,525$\\
    Reply \textit{mentions} user & Edge & $6,813,728$\\
    User \textit{tweeted} tweet & Edge & $2,368,697$\\
    Reply \textit{in\_response\_to} tweet & Edge & $2,784,446$\\
    \textbf{Total edges} & \textbf{Edge} & $\mathbf{12,333,396}$ \\
    \bottomrule
    \end{tabular}
    \caption{Descriptive statistics of \textit{ClimateWeb}}
    \label{tab:stats}
\end{table}


\section{Images within ClimateWeb}
\label{app:images}

We replace each image with 5 annotations, one for each super-category below: \\

\noindent\textbf{(i) \textit{animals}}: pets, farm animals, polar bear, land mammal, sea mammal, fish, amphibian/reptile, invertebrates, birds, other/mixed animals, no animals 

\noindent\textbf{(ii) \textit{climate action}}: protest, politics, sustainable energy, fossil energy, other climate action, no climate action 

\noindent\textbf{(iii) \textit{consequences}}: biodiversity loss, covid/health, drought, floods, wildfires, other extreme weather, melting ice, sea level rise, rising temperature, human rights, economic consequences, other consequences, no consequences

\noindent\textbf{(iv) \textit{setting}}: residential/commercial, industrial, agricultural/rural, indoor space, arctic/antarctic, ocean/coastal, desert, forest/jungle, other nature, outer space, other setting, no setting

\noindent\textbf{(v) \textit{type}}: photo, photo collage, illustration, meme, data visualisation, screenshot/text, infographic, poster/event invitation, other type
\\

We annotate images based on Gemini \cite{gemini_team_gemini_2023_submitted} image captions that we map to the labels using Llama 3.0 \cite{llama3herd}.
\citet{prasse2023towards} have annotated a similar corpus based on hashtags and, in later works, proposed the here employed pipeline \cite{prasse2026codebooks}.

We validated the label quality by comparing the label to three independent QualityMatch human-generated annotations using HARI \cite{qualitymatch}, as shown in \Cref{tab:qm_stats}.

\begin{table}[ht]
\small
    \centering
    \begin{tabular}{lcccc}
    \toprule
    Super-category & Accept &  All accept & 1 ``Can't Solve'' & Multiple ``Can't Solve'' \\
    \midrule
    \textit{Animals} & 95.71\% & 78.29\% & 0.64\% & 0.01\% \\
    \textit{Climate action} & 92.47\% & 63.81\% & 3.28\% & 0.06\% \\
    \textit{Consequences} & 93.97\% & 60.59\% & 2.34\% & 0.04\% \\
    \textit{Setting} & 67.33\% & 32.30\% & 6.85\% & 0.19\% \\
    \textit{Type} & 71.74\% & 58.29\% & 2.01\% & 0.02\% \\
    \bottomrule
    \end{tabular}
    \caption{Annotation statistics for \citet{qualitymatch} label validation on \textit{ClimateTV}.}
    \label{tab:qm_stats}
\end{table}

\section{User Node Features}
\label{app:features}
We summarize how each user is encoded into the 385-dimensional node feature used by the GNN. The encoding has two parts: selecting and embedding a user's content, and blending that content with the user's profile description.

\subsection{Interaction-Recency Selection}
\label{app:en_score}
For each user, we keep the top-100 tweets across the five interaction patterns (\Cref{app:edges}), ranked by a composite interaction-recency score that favors content that is both popular and recent. For tweet $i$,
{\footnotesize 
\begin{equation}
\label{eq:en_score}
    s_i = \alpha\,\tilde{e}_i + \beta\,\tilde{r}_i, \qquad \alpha = 0.6,\ \beta = 0.4 .
\end{equation}}
The interaction term floors the total interactions at one, log-transforms them to dampen outliers, and min--max normalizes the result:
{\footnotesize 
\begin{equation}
    e_i = \max\!\left(\text{likes}_i + \text{retweets}_i + \text{quotes}_i + \text{replies}_i,\ 1\right),
\end{equation}
\begin{equation}
    \tilde{e}_i = \frac{\ln(1 + e_i)}{\max_{j}\,\ln(1 + e_j)} .
\end{equation}}
The recency term scales tweet age linearly so the most recent tweet scores one:
\begin{equation}
    \tilde{r}_i = \frac{\text{created\_at}_i - \min_j \text{created\_at}_j}{\max_j\left(\text{created\_at}_j - \min_k \text{created\_at}_k\right)} .
\end{equation}
Both terms lie in $[0,1]$, so $s_i \in [0,1]$.

\subsection{Adaptive Tweet--Description Blend}
\label{app:embedding}
We embed each selected tweet with \path{all-MiniLM-L6-v2} ($d=384$) and aggregate the embeddings into a single vector using the interaction-recency scores as weights:
\begin{equation}
    \mathbf{v}_{\text{tweet}} = \sum_{i=1}^{n} s_i\,\mathbf{x}_i .
\end{equation}
We then merge this content vector with the profile-description embedding $\mathbf{v}_{\text{desc}}$. Because the description is most informative when a user posts little, we set an adaptive description weight that decays with the tweet count $n$:
\begin{equation}
    w_{\text{desc}} = \min\!\left(0.5,\ 0.1 + \frac{30}{n + 30}\right), \qquad w_{\text{tweet}} = 1 - w_{\text{desc}} .
\end{equation}
The weight ranges from $0.5$ for a user with no tweets to $0.1$ for highly active users. After $\ell_2$-normalizing both vectors, the final user embedding is
\begin{equation}
    \mathbf{u} = w_{\text{tweet}}\,\mathbf{v}_{\text{tweet}} + w_{\text{desc}}\,\mathbf{v}_{\text{desc}} .
\end{equation}
Appending the tweet count to $\mathbf{u}$ gives the 385-dimensional node feature.

\section{ClimateWeb\_User}
\label{app:edges}

\textit{ClimateWeb\_User} knowledge graph schema as an extension of \textit{ClimateWeb} summarized in \Cref{tab:climateweb_user_schema}. It retains all \textit{ClimateWeb} attributes and lists only the additional user-level attributes introduced for the active-user subgraph. Because \textit{ClimateWeb\_User} is filtered to the active-user subset described in~\Cref{app:subset}, its node and edge counts are lower than those of \textit{ClimateWeb}, while it adds a new \textit{User:interacts:User} edge, defined below.

\begin{table*}[ht]
\centering
\small
\setlength{\tabcolsep}{4pt}
\begin{tabularx}{\textwidth}{ll>{\raggedright\arraybackslash}p{5cm}lX}
\toprule
\textbf{Node} & \textbf{Attribute} & \textbf{Type} & \textbf{Example} \\
\midrule
\multirow{3}{*}{User}
 & is\_broker & boolean & \texttt{true} \\
 & community\_id & integer & \texttt{13605} \\
 & ei\_index & float & \texttt{0.24843160251625973} \\
\midrule
\bottomrule
\end{tabularx}
\caption{Data schema and features for the \textit{ClimateWeb\_User} network dataset. This table lists only the attributes added on top of \textit{ClimateWeb} for the active-user subgraph.}
\label{tab:climateweb_user_schema}
\end{table*} 

We derive an undirected \textit{User:interacts:User} edge whenever two users are linked through a shared tweet or reply node. Five relational patterns produce these edges:
\begin{enumerate}
    \item \path{(u1)-[:TWEETED]->(Tweet)-[:MENTIONS]->(u2)}
    \item \path{(u1)<-[:MENTIONS]-(Reply)-[:MENTIONS]->(u2)}
    \item \path{(u1)<-[:MENTIONS]-(Tweet)-[:MENTIONS]->(u2)}
    \item \path{(u1)<-[:MENTIONS]-(Reply)-[:IN_RESPONSE_TO]->(Tweet)<-[:TWEETED]-(u2)}
    \item \path{(u1)<-[:MENTIONS]-(Reply)-[:IN_RESPONSE_TO]->(Tweet)-[:MENTIONS]->(u2)}
\end{enumerate}

The resulting \textit{User:interacts:User} edge is undirected and weighted by the number of instantiating paths between the two users across all five patterns. \textit{ClimateWeb\_User} therefore comprises two structurally distinct layers. The \emph{heterogeneous layer} is inherited unchanged from \textit{ClimateWeb} but restricted to the active-user subset containing \emph{user}, \emph{tweet}, and \emph{reply} nodes connected by the directed \texttt{tweeted}, \texttt{mentions}, and \texttt{in\_response\_to} edges. The \emph{derived user--user layer} added on top is homogeneous, undirected, and weighted. All analyses requiring a single-relation graph operate on the derived layer, for instance, GNN message passing (\Cref{sec:user_attr}), Leiden community detection (\Cref{sec:cd_stat}), and brokerage identification. Content-linked analyses continue to use the heterogeneous layer.

\Cref{tab:stats_user} reports descriptive statistics for the three node types and the four inherited edge types, distinguishing \textit{mentions} edges originating from replies versus tweets, together with the derived \textit{interacts} edge.

\begin{table}[ht]
    \small
    \centering
    \begin{tabular}{lcr}
    \toprule
    Name & Type  & Count  \\
    \midrule
    \textit{Tweet} & Node & $1,857,954$ \\
    \textit{User} & Node & $131,205$ \\
    \textit{Reply} & Node & $2,784,446$\\
    \midrule
    Tweet \textit{mentions} user & Edge & $290,452$\\
    Reply \textit{mentions} user & Edge & $4,604,258$\\
    User \textit{tweeted} tweet & Edge & $1,813,191$\\
    Reply \textit{in\_response\_to} tweet & Edge & $2,420,285$\\
    User \textit{interacts} user & Edge & $3,095,903$\\
    \bottomrule
    \end{tabular}
    \caption{Descriptive statistics of \textit{ClimateWeb\_User}}
    \label{tab:stats_user}
\end{table}

\section{Tweet Node Extension}
\label{app:usernodeext}

\Cref{tab:spacy_ner} contains an overview of the 18 categories that spaCy \cite{spacy} can automatically detect. 

\begin{table}[htbp]
\centering
\small
\begin{tabularx}{\textwidth}{l X X}
\toprule
\textbf{Header / Entity Type} & \textbf{Description} & \textbf{Example Items Detected} \\
\midrule
\texttt{PERSON}       & People, including fictional characters & Albert Einstein, Sherlock Holmes, Beyonce \\
\texttt{NORP}         & Nationalities, religious, or political groups & French, Buddhist, Republican, Samurai \\
\texttt{FAC}          & Buildings, airports, highways, bridges, etc. & Golden Gate Bridge, Heathrow Airport, Empire State Building \\
\texttt{ORG}          & Companies, agencies, institutions, etc. & Google, United Nations, NASA, Harvard University \\
\texttt{GPE}          & Geopolitical entities (countries, cities, states) & Japan, London, California, Mount Everest (region) \\
\texttt{LOC}          & Non-GPE locations, mountain ranges, bodies of water & Lake Tahoe, Sahara Desert, Milky Way, Amazon River \\
\texttt{PRODUCT}      & Objects, vehicles, foods, etc. (Not services) & iPhone, Boeing 747, PlayStation 5, Doritos \\
\texttt{EVENT}        & Named hurricanes, battles, wars, sports events & World War II, Super Bowl, Olympic Games, Hurricane Katrina \\
\texttt{WORK\_OF\_ART} & Titles of books, songs, movies, paintings, etc. & Mona Lisa, Harry Potter, Bohemian Rhapsody, The Matrix \\
\texttt{LAW}          & Named laws, acts, or legal documents & First Amendment, GDPR, Treaty of Versailles \\
\texttt{LANGUAGE}     & Any named language & English, Mandarin, Python (in linguistic contexts), Swahili \\
\texttt{DATE}         & Absolute or relative dates or periods & 2026, 23rd of July, last Friday, Middle Ages \\
\texttt{TIME}         & Times smaller than a day & 2:30 PM, four hours, midnight \\
\texttt{PERCENT}      & Percentage, including ``\%'' & 50\%, twenty percent, 0.5\% \\
\texttt{MONEY}        & Monetary values, including unit & \$100, 50 euros, 5 million yen \\
\texttt{QUANTITY}     & Measurements, as of weight or distance & 10 km, 5 lbs, 30 miles per hour \\
\texttt{ORDINAL}      & ``first'', ``second'', etc. & first, 2nd, third, 100th \\
\texttt{CARDINAL}     & Numerals that do not fall under another type & 3, three, 10,000, one million \\
\bottomrule
\end{tabularx}
\caption{spaCy Default Named Entity Recognition (NER) Categories with Examples}
\label{tab:spacy_ner}
\end{table}


\section{LLM Seed Labeling}
\subsection{Stratified Sampling for Seed Labeling}
\label{app:sampling}
To draw a representative 10\% sample for LLM labeling, we stratify active users by interaction count into five bins: very low (0--5), low (6--10), medium (11--20), high (21--40), and very high (41+). Because high-activity users are rare, proportional allocation would under-represent them; we instead assign an equal quota to each bin and sample uniformly at random within bins. When a bin holds fewer users than its quota, we take all available users and redistribute the shortfall uniformly across the remaining pool. This yields 20{,}998 labeled users spanning the full activity spectrum.

\subsection{Labeling Performance}
\label{app:llm_models}
\Cref{tab:llm_models} reports the best configuration of each model and of the majority-vote ensemble on the 800-user human-validated set. Mixtral is the strongest single model, which is why it breaks ties in the ensemble; the ensemble in turn attains the highest macro F1 at near-equal accuracy, reflecting more balanced performance across the imbalanced actor types.
\begin{table}[ht]
\centering
\small
\setlength{\tabcolsep}{8pt}
\begin{tabular}{lrr}
\hline
\textbf{Model} & \textbf{Acc.\ (\%)} & \textbf{Macro F1} \\
\hline
Qwen2.5-7B               & 59.2 & 0.546 \\
Llama-3.1-8B             & 62.3 & 0.553 \\
Mixtral-8x7B             & 67.1 & 0.590 \\
Ensemble (majority vote) & 66.6 & 0.610 \\
\hline
\end{tabular}
\caption{Best per-model configuration and the majority-vote ensemble on the 800-user human-validated set. Macro F1 over the seven actor types. The ensemble labels are the seed labels used to train the GNN.}
\label{tab:llm_models}
\end{table}

We have ablated three prompt designs (\Cref{prompt:basic,prompt:improved,prompt:simplified}) and access to user documents (clean vs. full).

\begin{promptbox}{Basic}
\label{prompt:basic}
You are a social science expert and professional in media analysis. Classify the following $\mathbb{X}$ (Twitter) user into ONE of the following categories: \{labels\}\smallskip

Tips: 'citizen' is a general public user, 'organization' is a corporate or non-NGO entity, 'other' is for unclassifiable users.\smallskip

User profile: Username: \{username\} $|$ Description: \{description\}[cite: 1]

Recent behavior: Tweets: \{tweet\_t\_text\} $|$ Replies mentioning user: \{reply\_text\} $|$ Tweet mentions: \{tweet\_m\_text\}\smallskip

CRITICAL: Respond with ONLY the category name in lowercase. One word. Answer:[cite: 1]
\end{promptbox}

\begin{promptbox}{Improved (Activist definition shown; other types follow same pattern)}
\label{prompt:improved}
You are an expert social scientist specializing in social media discourse analysis and actor classification. Classify a Twitter user into ONE of 8 categories: \{labels\}\smallskip

Label definitions:\\
'activist': An individual primarily focused on advocating for a specific social, political, or environmental cause. Otherwise it's a citizen when it has no other profession role.\\
-- If a user only tweets about climate change and $<$20\% personal content $\rightarrow$ Activist.\\
-- If posting fundraisers, rallies, or coordinated campaigns $\rightarrow$ Activist.\\
-- Protesting for other social topics still falls as Activist.\smallskip

[citizen, organization, ngo, scientist/academic, journalist, politician, others: definitions omitted for brevity]\smallskip

User profile: Username: \{username\} $|$ Description: \{description\} $|$ Verified: \{is\_verified\} $|$ Interactions: \{interaction\}[cite: 1]

Recent behavior: Tweets: \{tweet\_t\_text\} $|$ Replies: \{reply\_text\} $|$ Tweet mentions: \{tweet\_m\_text\}\smallskip

CRITICAL: Respond with ONLY the category name in lowercase. One word. Answer:[cite: 1]
\end{promptbox}

\begin{promptbox}{Simplified (Activist definition shown; other types follow same pattern)}
\label{prompt:simplified}
System Role: You are an expert social scientist. Classify a Twitter user into ONE of 8 categories.\smallskip

Label definitions \& Key indicators:\\
'activist': PRIMARY ROLE is advocating for a social, political, or environmental cause.\\
-- Bio explicitly states activist role (e.g., 'Climate activist', 'Organizer')\\
-- Consistently mobilizes others through fundraisers, rallies, or campaigns\smallskip

Important: If uncertain between activist and citizen, check if bio states activist role.\smallskip

[Other types: same structured format with key indicators and ''Important'' rules]\smallskip

Classification priority: 1. Check bio for explicit professional role; use that category. 2. If organization/institutional, check if NGO or for-profit. 3. Default to citizen.\smallskip

Input Data: Username: \{username\} $|$ Description: \{description\} $|$ Tweets: \{tweet\_t\_text\}[cite: 1]
\end{promptbox}

The full ablation can be found in \Cref{tab:llm_labeling}.

\begin{table*}[ht]
\centering
\begin{tabular}{lllcc}
\toprule
\textbf{LLM} & \textbf{User Documents} & \textbf{Prompts} & \textbf{Accuracy (\%)} & \textbf{$F_1$ Score} \\
\midrule
\multirow{5}{*}{Qwen2.5-7B-Instruct} 
 & clean & basic & 41.12 & 0.4356 \\
 & clean & improved & 40.25 & 0.4317 \\
 & full & improved & 43.12 & 0.4549 \\
 & clean & simplified & \underline{\textbf{58.63}} & \underline{\textbf{0.5944}} \\
 & full & simplified & 56.38 & 0.5802 \\
\midrule
\multirow{5}{*}{Llama-3.1-8B-Instruct} 
 & clean & basic & \underline{61.50} & \underline{0.6039} \\
 & clean & improved & 44.38 & 0.4824 \\
 & full & improved & 40.75 & 0.4392 \\
 & clean & simplified & \underline{61.50} & 0.6013 \\
 & full & simplified & 58.25 & 0.5805 \\
\midrule
\multirow{5}{*}{Mixtral-8x7B-Instruct} 
 & clean & basic & 59.38 & 0.5330 \\
 & clean & improved & 62.12 & 0.6124 \\
 & full & improved & 62.00 & 0.6120 \\
 & clean & simplified & 65.88 & 0.6267 \\
 & full & simplified & \underline{\textbf{66.25}} & \underline{\textbf{0.6422}} \\
\bottomrule
\end{tabular}
\caption{Comparison of LLM labeling for human-labeled user nodes (800 records) across configurations, from the configuration-selection run ($F_1$ is support-weighted). Best overall in \textbf{bold}; best per model \underline{underlined}. The selected configurations are re-scored with macro F1 in \Cref{tab:llm_models}.}
\label{tab:llm_labeling}
\end{table*}

\section{Inferred Labels Validation}
\label{app:label_validation}
We check whether the GNN-inferred actor types are consistent with the interaction structure, independent of the text features used to predict them, using two graph-level statistics computed over the whole user--user interaction graph. (These describe actor types across the entire graph; the community structure used later is defined separately in \Cref{sec:cd_stat}.)

\paragraph{Degree statistics}
Mean node degree follows an actor-type hierarchy: Politicians, Activists, and NGOs form the high-degree group, followed by Journalists, then Scientists/Academics and Organizations, with Citizens lowest; the order within the high-degree group is not robust to label noise (\Cref{app:actor_robustness}).
This group thus sits at the center of the interaction graph as high-degree hubs that connect across professional boundaries, while Citizens occupy the low-degree periphery as information receivers rather than broadcasters.
Activists show extreme degree inequality (a few movement leaders with very high reach), consistent with a star-shaped mobilization structure.

\paragraph{Neighbor composition (homophily).}
The homophily ratio of an actor type, the share of all neighbors of its users that have the same type (unweighted, pooled over users), separates clustering roles from bridging roles: Citizens are most homophilic ($0.50$, tight like-with-like neighborhoods), followed by NGOs ($0.37$), Activists ($0.29$), and Organizations ($0.27$); Scientists/Academics ($0.24$), Politicians ($0.19$), and Journalists ($0.16$) are least homophilic, linking dissimilar users rather than clustering, although their order does not hold on low-confidence labels (\Cref{app:actor_robustness}). \Cref{tab:struct_validation} reports both statistics per actor type.

\begin{table}[ht]
\centering
\small
\setlength{\tabcolsep}{4pt}
\begin{tabular}{lrrrr}
\hline
\textbf{Actor Type} & \textbf{Count} & \textbf{Mean deg.} & \textbf{Std} & \textbf{Homophily} \\
\hline
Politician         & 5{,}294   & 58.9 & 195.3 & 0.19 \\
Activist           & 17{,}617  & 53.9 & 194.6 & 0.29 \\
NGO                & 19{,}960  & 47.5 & 164.9 & 0.37 \\
Journalist         & 8{,}615   & 37.0 & 148.3 & 0.16 \\
Scientist/Academic & 12{,}597  & 27.8 & 92.3  & 0.24 \\
Organization       & 27{,}889  & 25.2 & 125.9 & 0.27 \\
Citizen            & 120{,}725 & 15.0 & 48.9  & 0.50 \\
\hline
\end{tabular}
\caption{Degree statistics and neighbor homophily (unweighted, pooled over users) by actor type over the full interaction graph (212{,}697 nodes). High mean degree marks hubs (Politicians, Activists, NGOs); large std marks degree inequality or star structures (Activists, Politicians); high homophily marks tight clusters (Citizens) and low homophily marks bridges (Journalists, Politicians).}
\label{tab:struct_validation}
\end{table}

These graph-level signatures match the expected discursive roles and prior network studies of online activism and science communication~\cite{gonzalez2013broadcasters,conover2011political}, supporting the use of the inferred labels in the downstream analyses.

\section{Actor-Type Reliability}
\label{app:actor_reliability}

\subsection{Human Evaluation and Confidence}
The 800 human-annotated users (\Cref{app:actor_type}) were all sampled from the GNN's held-out test split, so they form an independent human test set.
A user's confidence is the highest softmax probability of DeepGraphSAGE-4, released as \texttt{actor\_type\_confidence}.
\Cref{tab:conf_threshold} shows that accuracy against human labels rises monotonically with the confidence threshold, and \Cref{tab:conf_by_type} shows that minority types receive systematically lower confidence.
Across confidence quintiles of the human test set, accuracy is 37\%, 48\%, 62\%, 78\%, and 86\%.
Confidence is informative but overconfident: mean confidence on the human test set is 0.72 vs.\ 62.1\% accuracy (expected calibration error 0.10, 10 equal-width bins).
It should therefore be used to rank, filter, or weight labels, not read as a calibrated probability.

\begin{table}[h]
\centering
\small
\begin{tabular}{lrrrrrr}
\hline
Confidence $\geq$ & -- & 0.3 & 0.5 & 0.7 & 0.8 & 0.9 \\
\hline
Active users kept (\%) & 100 & 98.2 & 79.1 & 56.4 & 44.5 & 29.5 \\
Human test users kept & 800 & 786 & 646 & 450 & 354 & 213 \\
Accuracy vs.\ human (\%) & 62.1 & 62.7 & 68.3 & 76.9 & 81.1 & 85.9 \\
\hline
\end{tabular}
\caption{Coverage (over all 212{,}697 active users) and accuracy against the 800 human labels at increasing confidence thresholds.}
\label{tab:conf_threshold}
\end{table}

\begin{table}[h]
\centering
\small
\begin{tabular}{lrrr}
\hline
Predicted type & Mean conf. & Median conf. & Share $\geq 0.7$ (\%) \\
\hline
Citizen            & 0.80 & 0.87 & 73 \\
Journalist         & 0.69 & 0.71 & 51 \\
Politician         & 0.69 & 0.71 & 51 \\
Scientist/Academic & 0.65 & 0.65 & 44 \\
Organization       & 0.62 & 0.61 & 37 \\
NGO                & 0.59 & 0.58 & 31 \\
Activist           & 0.55 & 0.52 & 20 \\
\hline
\end{tabular}
\caption{Confidence by predicted actor type over all 212{,}697 active users.}
\label{tab:conf_by_type}
\end{table}

\paragraph{Error structure.}
Errors concentrate on the boundary with \textit{citizen}: 89\% of human-labeled citizens are predicted correctly, but 47\% of activists, 41\% of politicians, and 35\% of journalists are predicted as citizens, and 55\% of all misclassified non-citizens end up as citizens.
The weakest boundary is activist vs.\ NGO: of the users predicted as activists, 30\% are activists and 27\% NGOs by human label.
Analyses that need this distinction can merge both into one advocacy group or use the high-confidence subset.

\subsection{Downstream Robustness}
\label{app:actor_robustness}
We rerun every actor-type-based analysis of the paper (community typology, \Cref{app:community_types}; broker composition, \Cref{sec:cd_stat}; degree and homophily, \Cref{app:label_validation}) under four label sets: all predictions (as reported), high-confidence predictions ($\geq 0.7$), low-confidence predictions ($< 0.7$), and the LLM seed labels without propagation.
As a stress test, we also draw 200 relabelings of all users, each replacing a user's label with a draw from $P(\text{human label} \mid \text{predicted label})$, estimated on a bootstrap sample of the 800 human-labeled users; this changes about 38\% of labels.
\Cref{tab:label_quality_downstream} relates label quality to per-type statistics, and \Cref{tab:claims_robustness} lists whether each claim of the paper holds.

\begin{table}[h]
\centering
\small
\begin{tabular}{lrrrrr}
\hline
Label set & Acc.\ (\%) & Citizen F1 & Activist F1 & Citizen hom. & Activist hom. \\
\hline
All (reported)           & 62.1 & 0.76 & 0.26 & 0.50 & 0.29 \\
High conf.\ ($\geq 0.7$) & 76.9 & 0.86 & 0.18 & 0.77 & 0.34 \\
Low conf.\ ($< 0.7$)     & 43.1 & 0.50 & 0.28 & 0.32 & 0.32 \\
LLM seed                 & 66.6 & 0.78 & 0.34 & 0.45 & 0.29 \\
\hline
\end{tabular}
\caption{Label quality against the 800 human labels and the resulting per-type homophily. Citizen labels improve with confidence, and citizen homophily rises accordingly; activist labels are not improved by filtering.}
\label{tab:label_quality_downstream}
\end{table}

\begin{table}[h]
\centering
\small
\begin{tabular}{lccccc}
\hline
Claim & All & $\geq 0.7$ & $< 0.7$ & Seed & Noise (\% runs) \\
\hline
Type I: NGOs most over-represented                   & \checkmark & \checkmark & \checkmark & \checkmark & 99.5 \\
Type I: Politicians over-represented                 & \checkmark & \checkmark & \checkmark & \checkmark & 100 \\
Type II: Organizations \& Scientists top-2           & \checkmark & \checkmark & \checkmark & \checkmark & 100 \\
Type III: Citizens most over-represented             & \checkmark & \checkmark & \checkmark & \checkmark & 100 \\
Type III: Journalists \& Activists over-represented  & \checkmark & \checkmark & \checkmark & \checkmark & 64.5 \\
Type III: NGOs \& Organizations under-represented    & \checkmark & \checkmark & \checkmark & \checkmark & 100 \\
Citizens: lowest broker ratio                        & \checkmark & \checkmark & \checkmark & \checkmark & 100 \\
NGOs, Activists, Politicians: top-3 broker ratio     & \checkmark & \checkmark & \checkmark & \checkmark & 87.0 \\
Citizens: most homophilic                            & \checkmark & \checkmark & $\times$   & \checkmark & 100 \\
Politicians: highest mean degree                     & \checkmark & \checkmark & \checkmark & \checkmark & 29.0 \\
Journalists: least homophilic                        & \checkmark & \checkmark & $\times$   & \checkmark & 7.5 \\
\hline
Community actor profile, $r$ with reported           & 1.00 & 0.98 & 0.97 & 0.96 & 0.94 \\
\hline
\end{tabular}
\caption{Robustness of the paper's actor-type claims across label sets. Composition-level findings (community typology, brokers) hold under every label set; per-type degree and homophily rankings do not hold on low-confidence labels or under simulated noise, so the main text states them at group level.}
\label{tab:claims_robustness}
\end{table}

Label noise thus leaves composition-level findings intact but biases per-type statistics, mainly by blurring contrasts between types (under simulated noise, citizen homophily falls from 0.50 to 0.36).
We recommend reporting new per-type analyses both on all labels and on the high-confidence subset; the label table and the robustness script are released with the dataset.

\section{Human Annotation}
\label{app:ha}

\subsection{Sentiment}
\label{app:sentiment_annotation}
We manually annotated $N = 900$ tweets for sentiment, independently checked by two annotators. \Cref{tab:sentiment_agreement} compares the two annotators' final labels directly over all $900$ tweets. Cohen's $\kappa$ between the first two annotators is $0.87$ ($p_o = 0.911$, $p_e = 0.333$). Residual disagreement concentrates at the negative$\leftrightarrow$neutral boundary, with almost no crossover between the opposing negative and positive classes.

\begin{table}[ht]
    \centering
    \small
    \setlength{\tabcolsep}{6pt}
    \begin{tabular}{lrrrr}
        \toprule
        & Neg & Neu & Pos & $\Sigma$ \\
        \midrule
        Neg & \textbf{285} & 28  & 0   & 313 \\
        Neu & 16  & \textbf{265} & 26  & 307 \\
        Pos & 2   & 8   & \textbf{270} & 280 \\
        \midrule
        $\Sigma$ & 303 & 301 & 296 & 900 \\
        \bottomrule
    \end{tabular}
    \caption{Sentiment confusion matrix for human annotations (annotators A / B). $p_o = 0.911$, $p_e = 0.333$, $\kappa = 0.87$.}
    \label{tab:sentiment_agreement}
\end{table}

\subsection{Emotion}
\label{app:emotion_annotation}
We manually annotated $N = 900$ tweets for emotion, following a two-annotator-plus-adjudication protocol. \Cref{tab:emotion_agreement} compares the first two annotators' labels directly over the $900$ tweets both of them labeled. Cohen's $\kappa$ between the two annotators is $0.61$ ($p_o = 0.65$, $p_e = 0.09$). Confusion concentrates between semantically adjacent classes (anger/disgust, fear/sadness, anticipation/optimism), and \emph{trust} shows the weakest agreement, with judgments scattered across several other categories. Column abbreviations: Ang (anger), Ant (anticipation), Dis (disgust), Fea (fear), Joy, Lov (love), Non (none), Opt (optimism), Pes (pessimism), Sad (sadness), Sur (surprise), Tru (trust).

\begin{table}[ht]
    \centering
    \small
    \setlength{\tabcolsep}{2pt}
    \begin{tabular}{lrrrrrrrrrrrrr}
        \toprule
        & Ang & Ant & Dis & Fea & Joy & Lov & Non & Opt & Pes & Sad & Sur & Tru & $\Sigma$ \\
        \midrule
        Ang & \textbf{82} & 5  & 19 & 0  & 0  & 0  & 0  & 3  & 3  & 10 & 6  & 7 & 135 \\
        Ant & 0  & \textbf{54} & 0  & 5  & 9  & 0  & 0  & 21 & 11 & 4  & 7  & 17 & 128 \\
        Dis & 4  & 3  & \textbf{43} & 0  & 1  & 2  & 0  & 0  & 11 & 2  & 9  & 6 & 81 \\
        Fea & 0  & 15 & 0  & \textbf{61} & 0  & 2  & 0  & 7  & 3  & 23 & 8  & 7 & 126 \\
        Joy & 0  & 2  & 3  & 1  & \textbf{60} & 2  & 0  & 1  & 0  & 1  & 2  & 2 & 74 \\
        Lov & 0  & 0  & 4  & 0  & 0  & \textbf{75} & 0  & 0  & 0  & 0  & 0  & 0 & 79 \\
        Non & 0  & 6  & 0  & 0  & 0  & 0  & \textbf{0}  & 0  & 0  & 0  & 0  & 0 & 6 \\
        Opt & 0  & 6  & 0  & 0  & 6  & 4  & 0  & \textbf{43} & 0  & 4  & 0  & 3 & 66 \\
        Pes & 0  & 2  & 0  & 0  & 0  & 0  & 0  & 0  & \textbf{69} & 2  & 0  & 1 & 74 \\
        Sad & 0  & 1  & 1  & 0  & 0  & 1  & 0  & 0  & 0  & \textbf{33} & 2  & 0 & 38 \\
        Sur & 2  & 0  & 0  & 0  & 0  & 0  & 0  & 0  & 0  & 1  & \textbf{50} & 3 & 56 \\
        Tru & 0  & 1  & 1  & 1  & 2  & 1  & 0  & 7  & 3  & 3  & 6  & \textbf{12} & 37 \\
        \midrule
        $\Sigma$ & 88 & 95 & 71 & 68 & 78 & 87 & 0 & 82 & 100 & 83 & 90 & 58 & 900 \\
        \bottomrule
    \end{tabular}
    \caption{Emotion confusion matrix for human annotations (annotators A / B). $p_o = 0.65$, $p_e = 0.09$, $\kappa = 0.61$.}
    \label{tab:emotion_agreement}
\end{table}

\newpage

\subsection{Rhetorical Style}
\label{app:rhetorical_style_annotation}
We manually annotated $N = 800$ tweets for rhetorical style, split across two annotation batches of $400$ tweets each, each labeled by a distinct annotator pair. \Cref{tab:rhetorical} compares each batch's two annotators directly. Cohen's $\kappa$ is $0.51$ for Batch~1 (annotators A / B; $p_o = 0.66$, $p_e = 0.31$) and $0.67$ for Batch~2 (annotators C / D; $p_o = 0.77$, $p_e = 0.31$). The dominant confusion involves \emph{emotive appeals}, most often conflated with \emph{logical reasoning} or \emph{positive self-construction}: it is the least consistently labeled category in Batch~1 (48\% agreement), and effectively tied with \emph{positive self-construction} for the weakest in Batch~2 (70\% vs.\ 70\%). \emph{Negative representation of the other} is recognized most reliably in Batch~1 (88\%), while \emph{logical reasoning} is most reliable in Batch~2 (85\%). Column abbreviations: EA (emotive appeals), LR (logical reasoning), NR (negative representation of the other), PS (positive self-construction).

\begin{table}[ht]
    \centering
    \small
    \setlength{\tabcolsep}{6pt}
    \begin{subtable}[t]{0.48\textwidth}
    \centering
    \begin{tabular}{lrrrrr}
        \toprule
        & EA & LR & NR & PS & $\Sigma$ \\
        \midrule
        EA & \textbf{75} & 37  & 2   & 42  & 156 \\
        LR & 15  & \textbf{129} & 8   & 19  & 171 \\
        NR & 1   & 1   & \textbf{22}  & 1   & 25 \\
        PS & 1   & 9   & 0   & \textbf{38} & 48 \\
        \midrule
        $\Sigma$ & 92 & 176 & 32 & 100 & 400 \\
        \bottomrule
    \end{tabular}
    \caption{Batch~1 (annotators A / B):\\ $p_o = 0.66$, $p_e = 0.31$, $\kappa = 0.51$}
    \end{subtable}
    \hfill
    \begin{subtable}[t]{0.48\textwidth}
    \centering
    \begin{tabular}{lrrrrr}
        \toprule
        & EA & LR & NR & PS & $\Sigma$ \\
        \midrule
        EA & \textbf{83} & 9   & 2   & 24  & 118 \\
        LR & 20  & \textbf{148} & 1   & 6   & 175 \\
        NR & 2   & 1   & \textbf{29}  & 6   & 38 \\
        PS & 13  & 8   & 0   & \textbf{48} & 69 \\
        \midrule
        $\Sigma$ & 118 & 166 & 32 & 84 & 400 \\
        \bottomrule
    \end{tabular}
    \caption{Batch~2 (annotators C / D):\\ $p_o = 0.77$, $p_e = 0.31$, $\kappa = 0.67$.}
    \end{subtable}
    \caption{Rhetorical-style confusion matrices for human annotations.}
    \label{tab:rhetorical}
\end{table}

\subsection{Named Entity Recognition}
\label{app:ner_annotation}
We manually annotated candidate entity spans for named entity recognition using the same two-annotator-plus-adjudication protocol. \Cref{tab:ner_agreement} compares the first two annotators' labels. Cohen's $\kappa = 0.83$ ($p_o = 0.85$, $p_e = 0.10$). Performance is near-perfect on well-defined, closed-vocabulary types (\textsc{cardinal}, \textsc{gpe}, \textsc{language}, \textsc{loc}, \textsc{norp}, \textsc{ordinal}, \textsc{percent}, \textsc{person}, \textsc{time}). Column abbreviations: CAR (cardinal), DAT (date), EVT (event), FAC (facility), GPE, LAN (language), LAW, LOC (location), MON (money), NON (none), NRP (nationalities/religious/political groups), ORD (ordinal), ORG (organization), PCT (percent), PER (person), PRD (product), QTY (quantity), TIM (time), WOA (work of art).

\begin{table*}[ht]
    \centering
    \tiny
    \setlength{\tabcolsep}{2pt}
    \resizebox{\textwidth}{!}{%
    \begin{tabular}{lrrrrrrrrrrrrrrrrrrrr}
        \toprule
        & CAR & DAT & EVT & FAC & GPE & LAN & LAW & LOC & MON & NON & NRP & ORD & ORG & PCT & PER & PRD & QTY & TIM & WOA & $\Sigma$ \\
        \midrule
        CAR & \textbf{111} & 0 & 0 & 0 & 0 & 0 & 0 & 0 & 0 & 0 & 0 & 0 & 0 & 0 & 0 & 0 & 0 & 0 & 0 & 111 \\
        DAT & 0 & \textbf{273} & 0 & 0 & 0 & 0 & 0 & 0 & 0 & 0 & 0 & 0 & 1 & 0 & 0 & 0 & 0 & 1 & 0 & 275 \\
        EVT & 0 & 0 & \textbf{99} & 0 & 0 & 0 & 0 & 0 & 1 & 0 & 0 & 0 & 1 & 0 & 0 & 0 & 0 & 0 & 1 & 102 \\
        FAC & 0 & 0 & 0 & \textbf{8} & 0 & 0 & 0 & 0 & 0 & 0 & 0 & 0 & 2 & 0 & 0 & 0 & 0 & 0 & 0 & 10 \\
        GPE & 0 & 0 & 0 & 0 & \textbf{229} & 0 & 0 & 0 & 0 & 0 & 1 & 0 & 1 & 0 & 1 & 0 & 0 & 0 & 0 & 232 \\
        LAN & 0 & 0 & 0 & 0 & 0 & \textbf{2} & 0 & 0 & 0 & 0 & 0 & 0 & 0 & 0 & 0 & 0 & 0 & 0 & 0 & 2 \\
        LAW & 0 & 0 & 0 & 0 & 0 & 0 & \textbf{9} & 0 & 0 & 0 & 0 & 0 & 0 & 0 & 0 & 0 & 0 & 0 & 0 & 9 \\
        LOC & 0 & 0 & 0 & 0 & 0 & 0 & 0 & \textbf{70} & 0 & 0 & 0 & 0 & 1 & 0 & 0 & 0 & 0 & 0 & 1 & 72 \\
        MON & 0 & 0 & 0 & 0 & 0 & 0 & 0 & 0 & \textbf{21} & 0 & 0 & 0 & 0 & 0 & 0 & 0 & 0 & 0 & 0 & 21 \\
        NON & 10 & 13 & 70 & 2 & 3 & 0 & 6 & 0 & 35 & \textbf{0} & 0 & 0 & 38 & 0 & 14 & 6 & 2 & 1 & 42 & 242 \\
        NRP & 0 & 0 & 1 & 0 & 0 & 0 & 0 & 0 & 0 & 0 & \textbf{58} & 0 & 1 & 0 & 1 & 0 & 0 & 0 & 0 & 61 \\
        ORD & 0 & 0 & 0 & 0 & 0 & 0 & 0 & 0 & 0 & 0 & 0 & \textbf{28} & 1 & 0 & 0 & 0 & 0 & 0 & 0 & 29 \\
        ORG & 0 & 0 & 0 & 0 & 0 & 0 & 0 & 0 & 0 & 0 & 0 & 0 & \textbf{244} & 0 & 0 & 0 & 0 & 0 & 0 & 244 \\
        PCT & 0 & 0 & 0 & 0 & 0 & 0 & 0 & 0 & 0 & 0 & 0 & 0 & 0 & \textbf{18} & 0 & 0 & 0 & 0 & 0 & 18 \\
        PER & 0 & 0 & 0 & 0 & 0 & 0 & 0 & 0 & 0 & 0 & 0 & 0 & 1 & 0 & \textbf{184} & 1 & 0 & 0 & 1 & 187 \\
        PRD & 0 & 0 & 0 & 0 & 0 & 0 & 0 & 0 & 0 & 0 & 0 & 0 & 0 & 0 & 0 & \textbf{7} & 0 & 0 & 0 & 7 \\
        QTY & 2 & 0 & 0 & 0 & 0 & 0 & 0 & 0 & 0 & 0 & 0 & 0 & 0 & 0 & 0 & 0 & \textbf{10} & 0 & 0 & 12 \\
        TIM & 0 & 0 & 0 & 0 & 0 & 0 & 0 & 0 & 0 & 0 & 0 & 0 & 0 & 0 & 0 & 0 & 0 & \textbf{36} & 0 & 36 \\
        WOA & 0 & 0 & 1 & 0 & 0 & 0 & 0 & 0 & 0 & 0 & 0 & 0 & 0 & 0 & 0 & 0 & 0 & 0 & \textbf{33} & 34 \\
        \midrule
        $\Sigma$ & 123 & 286 & 171 & 10 & 232 & 2 & 15 & 70 & 57 & 0 & 59 & 28 & 291 & 18 & 200 & 14 & 12 & 38 & 78 & 1{,}704 \\
        \bottomrule
    \end{tabular}}
    \caption{Named entity recognition confusion matrix (annotators A / B). $p_o = 0.85$, $p_e = 0.10$, $\kappa = 0.83$.}
    \label{tab:ner_agreement}
\end{table*}

\subsection{User Actor Type}
\label{app:actor_type}
To validate the actor-type labels, we manually annotated $800$ users drawn at random from the held-out test split of the seed-labeled set, so that none of them is used for training. Each user was independently assigned one actor type by two annotators, with a third annotator adjudicating disagreements to produce the final gold label. During annotation, we also allowed for the label \textit{Other}, however, after conflict resolution, all users were assigned one of the seven described labels.  The $800$ users were split into two batches of $400$, each labeled by a distinct annotator pair.

We quantify inter-annotator agreement with Cohen's $\kappa$. Both pairs reach moderate agreement: $\kappa \approx 0.49$ for Batch~1 (observed agreement $p_o = 0.62$, expected $p_e = 0.25$) and $\kappa \approx 0.54$ for Batch~2 ($p_o = 0.63$, $p_e = 0.19$), for a mean of $\kappa \approx 0.51$. The confusion matrices in \Cref{tab:actortype} show that residual disagreement concentrates on adjacent categories, most notably \emph{activist}/\emph{citizen} and \emph{organization}/\emph{NGO}/\emph{journalist},  reflecting genuine boundary cases in the taxonomy rather than random noise. All such cases were resolved by the third annotator.

Throughout, rows index the first annotator's label and columns the second; diagonal cells indicate agreement. Column abbreviations: Act (activist), Cit (citizen), NGO, Sci (scientist/academic), Pol (politician), Jrn (journalist), Org (organization), Oth (others).

\begin{table}[ht]
  \centering
  \small
  \setlength{\tabcolsep}{4pt}
  \begin{subtable}[t]{0.48\textwidth}
        \centering
  \begin{tabular}{l rrrrrrrr r}
    \toprule
     & Act & Cit & NGO & Sci & Pol & Jrn & Org & Oth & $\Sigma$ \\
    \midrule
    Act & \textbf{13} & 5   & 2  & 0  & 2  & 0  & 1  & 0 & 23 \\
    Cit & 16 & \textbf{140} & 2  & 5  & 3  & 1  & 11 & 0 & 178 \\
    NGO & 0  & 2   & \textbf{30} & 0  & 0  & 1  & 18 & 0 & 51 \\
    Sci & 4  & 7   & 1  & \textbf{11} & 1  & 0  & 19 & 0 & 43 \\
    Pol & 5  & 2   & 0  & 1  & \textbf{7}  & 0  & 0  & 0 & 15 \\
    Jrn & 4  & 6   & 0  & 0  & 0  & \textbf{8}  & 2  & 0 & 20 \\
    Org & 0  & 1   & 5  & 0  & 1  & 17 & \textbf{38} & 0 & 62 \\
    Oth & 0  & 8   & 0  & 0  & 0  & 0  & 0  & \textbf{0} & 8 \\
    \midrule
    $\Sigma$ & 42 & 171 & 40 & 17 & 14 & 27 & 89 & 0 & 400 \\
    \bottomrule
  \end{tabular}
  \caption{Batch~1 confusion matrix (annotators A / B): \\
  $p_o = 0.62$, $p_e = 0.25$, $\kappa \approx 0.49$.}
  \label{tab:confusion_b1}
\end{subtable}
\hfill
\begin{subtable}[t]{0.48\textwidth}
\centering
  \begin{tabular}{l rrrrrrrr r}
    \toprule
     & Act & Cit & NGO & Sci & Pol & Jrn & Org & Oth & $\Sigma$ \\
    \midrule
    Act & \textbf{32} & 19  & 1  & 16 & 3  & 0  & 4  & 0 & 75 \\
    Cit & 15 & \textbf{104} & 0  & 2  & 3  & 1  & 8  & 0 & 133 \\
    NGO & 0  & 2   & \textbf{22} & 2  & 0  & 1  & 6  & 0 & 33 \\
    Sci & 5  & 3   & 1  & \textbf{21} & 0  & 0  & 9  & 0 & 39 \\
    Pol & 0  & 5   & 0  & 0  & \textbf{15} & 0  & 2  & 0 & 22 \\
    Jrn & 1  & 3   & 2  & 1  & 0  & \textbf{19} & 20 & 0 & 46 \\
    Org & 0  & 2   & 9  & 0  & 0  & 0  & \textbf{38} & 0 & 49 \\
    Oth & 1  & 0   & 0  & 0  & 0  & 1  & 1  & \textbf{0} & 3 \\
    \midrule
    $\Sigma$ & 54 & 138 & 35 & 42 & 21 & 22 & 88 & 0 & 400 \\
    \bottomrule
  \end{tabular}
  \caption{Batch~2 confusion matrix (annotators C / D) \\
  $p_o = 0.63$, $p_e = 0.19$, $\kappa \approx 0.54$.}
  \label{tab:confusion_b2}
  \end{subtable}
  \caption{Actor type confusion matrix for human annotations with $\kappa \approx 0.51$.}
  \label{tab:actortype}
\end{table}

\section{User Profiling}
\subsection{Annotation}
\label{app:user_profiling}
\label{app:subset}
\Cref{sec:user_attr} profiles all 212{,}697 active users for actor-type classification. The downstream community and brokerage analyses, however, additionally require complete tweet-level feature profiles (sentiment, emotion, rhetorical style, topic, and visual attributes), so we restrict them to the subset of active users whose connected tweets carry all attribute labels. This yields 131{,}205 users: 14.4\% of all users, but the subset preserves 85.6\% of the total content (2{,}107{,}128 tweets), keeping the analyzed discourse essentially intact. Note that the 2{,}107{,}128 tweets account for both Authored and Received instances, resulting in multiple occurrences of the same underlying Tweet node. Filtering by feature completeness rather than down-sampling at random keeps the retained users representative of the high-content core of the network while bounding the cost of the community and brokerage computations.

\subsection{Behavioral User Types}
\label{app:user_type}
Alongside the actor type (identity) and structural position (community, brokerage) of \Cref{sec:user_attr}, we assign each profiled user a \emph{behavioral} type, \texttt{user\_type}, that records \emph{how} they participate, based on whether their connected tweets are authored, received, or both:
\begin{itemize}
    \item \textbf{Proactivists} (authored \emph{and} received; 34{,}481 users, 26.3\%): users who both create content and attract directed mentions or replies.
    \item \textbf{Broadcasters} (authored only; 65{,}520 users, 49.9\%): users who produce content but receive no directed mentions.
    \item \textbf{Targeted Listeners} (received only; 31{,}204 users, 23.8\%): users who are mentioned by others but author no tweets in the dataset.
\end{itemize}
The \texttt{user\_type} complements the actor type: actor type captures \emph{who} a user is, while \texttt{user\_type} captures \emph{how} they engage. Both enter the profile feature vector of \Cref{app:profile_features}.

\subsection{Authored and Received}
\label{app:content_profiles}
The polarization analysis (\Cref{subsec:linkpred}) compares the content a user produces against the content directed at them. For each user in the subset above, we therefore build two profiles. The \textbf{authored} profile aggregates the tweet-level attributes (\Cref{sec:user_attr}) over all tweets the user wrote; the \textbf{received} profile aggregates the same attributes over tweets that mention or reply-mention the user. For each categorical attribute, sentiment, emotion, rhetorical style, topic, visual type, and visual consequence, we aggregate by averaging the per-tweet class probabilities, yielding a probability distribution over that attribute's classes (e.g., an 11-dimensional emotion distribution). The authored--received gap used in \Cref{subsec:linkpred} is the absolute difference between these two distributions. This separation of authored from received content is what lets us test whether users consume the kind of content they produce.

\subsection{Profile Feature Vector}
\label{app:profile_features}
For each of the 131{,}205 profiled users (\Cref{app:user_profiling}) we assemble a profile vector that aggregates identity attributes, activity counts, and the authored/received content features above (\Cref{app:content_profiles}) over the user's connected tweets. \Cref{tab:user_profile_features} lists the full feature set. The features fall into four groups: \textit{identity} attributes (\texttt{actor\_type}, \texttt{user\_type}, and verification status) carried directly from the user node; \textit{activity} features counting authored and received interactions and unique tweets per link type; \textit{authored content} features aggregating the tweet-level attributes (\Cref{sec:user_attr}) over the tweets a user wrote; and \textit{received content} features mirroring the same aggregation over tweets that mention or reply-mention the user.

\begin{table*}[t]
\centering
\small
\begin{tabular}{llrl}
\hline
\textbf{Category} & \textbf{Feature (Pattern)} & \textbf{\# Cols} & \textbf{Description} \\
\hline
\multicolumn{4}{l}{\textit{Identity (11 columns)}} \\
& \texttt{user\_id} & 1 & unique identifier \\
& \texttt{actor\_type} & 1 & Predicted actor type label \\
& \texttt{user\_type} & 1 & Behavioral user type (~\Cref{app:user_type}) \\
& \texttt{actor\_*} & 7 & One-hot encoding for 7 actor types \\
& \texttt{verified} & 1 & Boolean verification status \\
\hline
\multicolumn{4}{l}{\textit{Activity (7 columns)}} \\
& \texttt{n\_authored\_tweets} & 1 & Count of unique authored tweets \\
& \texttt{n\_mentions\_replied\_tweets} & 1 & Count of unique reply-mentioned tweets \\
& \texttt{n\_mentioned\_tweets} & 1 & Count of unique mentioned tweets \\
& \texttt{n\_tweeted\_rel} & 1 & Out-degree: authored interaction count \\
& \texttt{n\_mentions\_tweet\_rel} & 1 & In-degree: mention interaction count \\
& \texttt{n\_mentions\_replied\_rel} & 1 & In-degree: reply-mention interaction count \\
& \texttt{visibility\_ratio} & 1 & (mention + reply-mention) / (authored + 1) \\
\hline
\multicolumn{4}{l}{\textit{Authored Content (58 columns) --- aggregated from user's own tweets}} \\
& \texttt{authored\_sentiment\_avg/std} & 2 & Mean and std of sentiment scores \\
& \texttt{authored\_emotion\_*\_prob} + entropy & 12 & Probability per emotion (11) + Shannon entropy \\
& \texttt{authored\_rs\_*\_prob} + entropy & 5 & Rhetorical style probs (4) + entropy \\
& \texttt{authored\_tc\_*\_prob} + entropy & 11 & Topic category probs (10) + entropy \\
& \texttt{authored\_vt\_*\_prob} + entropy & 9 & Visual type probs (8) + entropy \\
& \texttt{authored\_vc\_*\_prob} + entropy & 13 & Visual consequence probs (12) + entropy \\
& \texttt{authored\_avg/total\_likes/retweets/replies} & 6 & Engagement metrics (avg and total) \\
\hline
\multicolumn{4}{l}{\textit{Received Content (58 columns) --- same structure, aggregated from mention/reply-mention tweets}} \\
& \texttt{received\_sentiment\_avg/std} & 2 & Mean and std of sentiment scores \\
& \texttt{received\_emotion\_*\_prob} + entropy & 12 & Probability per emotion (11) + Shannon entropy \\
& \texttt{received\_rs\_*\_prob} + entropy & 5 & Rhetorical style probs (4) + entropy \\
& \texttt{received\_tc\_*\_prob} + entropy & 11 & Topic category probs (10) + entropy \\
& \texttt{received\_vt\_*\_prob} + entropy & 9 & Visual type probs (8) + entropy \\
& \texttt{received\_vc\_*\_prob} + entropy & 13 & Visual consequence probs (12) + entropy \\
& \texttt{received\_avg/total\_likes/retweets/replies} & 6 & Engagement metrics (avg and total) \\
\hline
\end{tabular}%
\caption{Full feature set for user profiling (134 columns). Authored and received content features share the same sub-dimensions; ``authored'' aggregates tweets the user wrote, ``received'' aggregates tweets mentioning or reply-mentioning the user.}
\label{tab:user_profile_features}
\end{table*}
\section{Community Type Composition}
\label{app:community_types}
We characterize each community by its actor-type composition, expressed as per-type $z$-scores against the global actor distribution, and group communities into the three types used in the main text: \textbf{Type~I (NGO)} communities show strong NGO over-representation ($z=+0.92$) with slight Politician over-representation; \textbf{Type~II (institutional)} communities are dominated by Organizations ($z=+0.70$) and Scientists/Academics ($z=+0.89$) and are the most insular; and \textbf{Type~III (citizen)} communities peak on Citizens ($z=+1.00$), supported by Journalists and Activists, with NGOs and Organizations largely absent.

We validate the three-type grouping rather than assuming it: hierarchical clustering and $K$-means ($K=3$) yield the same silhouette score ($0.215$), indicating that the moderate three-cluster structure is a property of the data rather than an artifact of a single algorithm.
\section{Polarization Correlation}
\label{app:indiv_pol}

We test whether the association between content and network structure (i) holds across all communities and does not depend on which communities are included, and (ii) holds at finer granularity, at the level of individual users.

\paragraph{Communities and tests.}
We use all 21 main communities with more than 500 members (107{,}283 users). For each community we correlate its $E-I$ Index with its authored--received gap. We report Pearson's $r$ with a 95\% two-stage bootstrap confidence interval ($B = 1{,}000$). The bootstrap resamples communities, and each sampled community contributes one replicate from a bootstrap over its users. We also report the classical Fisher-$z$ interval. $p$-values come from 10{,}000 permutations of the $E-I$ Index across communities. They are corrected for multiple testing with the Benjamini--Hochberg procedure, which controls the false discovery rate (FDR), over the ten primary tests (five dimensions $\times$ two levels). The cluster-level intervals are conditional on the K-Means clustering of each community.

\paragraph{User-level gap.}
For each dimension $d$, the User-Level Gap aggregates the absolute differences in feature probabilities across all $N$ users within a community:
$$\text{Community Gap}^{\text{user}}_d = \frac{1}{N \cdot F_d} \sum_{i=1}^{N} \sum_{f=1}^{F_d} \left| \bar{x}^{\,\text{auth}}_{i,f} - \bar{x}^{\,\text{recv}}_{i,f} \right|$$
where $\bar{x}^{\,\text{auth}}_{i,f}$ and $\bar{x}^{\,\text{recv}}_{i,f}$ denote user $i$'s mean authored and received probabilities for feature $f$ in dimension $d$.

\paragraph{Results.}
\Cref{tab:ei_gap_21} reports all ten tests. At the cluster level, the gap rises with the $E-I$ Index in every dimension. The correlation is moderate for rhetorical style, topic, visual type and visual consequence ($r = 0.50$--$0.56$) and weak for emotion ($r = 0.21$). Topic, visual type and visual consequence are significant at FDR $0.05$ ($q = 0.044$), and rhetorical style falls just short ($q = 0.052$). At the user level, correlations are weak and insignificant in every dimension ($r = -0.19$ to $+0.10$, all $q \geq 0.69$). Within an isolated community, individual users' authored--received gaps are not smaller than those of users in outward-facing communities.

\begin{table}[h]
\centering
\small

\begin{tabular}{llccccc}
\toprule
Level & Dimension & $r$ & 95\% bootstrap CI & Fisher-$z$ CI & $p_{\text{perm}}$ & $q$ \\
\midrule
Cluster & Emotion            & $+0.21$ & $[-0.25, +0.63]$ & $[-0.24, +0.59]$ & 0.353 & 0.697 \\
        & Rhetoric           & $+0.50$ & $[+0.03, +0.76]$ & $[+0.09, +0.77]$ & 0.021 & 0.052 \\
        & Topic              & $+0.53$ & $[-0.08, +0.78]$ & $[+0.13, +0.78]$ & 0.013 & 0.044 \\
        & Visual Type        & $+0.56$ & $[-0.08, +0.81]$ & $[+0.17, +0.80]$ & 0.008 & 0.044 \\
        & Visual Consequence & $+0.55$ & $[-0.11, +0.78]$ & $[+0.15, +0.79]$ & 0.010 & 0.044 \\
\midrule
User    & Emotion            & $-0.07$ & $[-0.54, +0.40]$ & $[-0.49, +0.37]$ & 0.751 & 0.837 \\
        & Rhetoric           & $-0.19$ & $[-0.54, +0.21]$ & $[-0.57, +0.27]$ & 0.418 & 0.697 \\
        & Topic              & $+0.07$ & $[-0.42, +0.44]$ & $[-0.37, +0.49]$ & 0.753 & 0.837 \\
        & Visual Type        & $+0.10$ & $[-0.33, +0.47]$ & $[-0.35, +0.51]$ & 0.659 & 0.837 \\
        & Visual Consequence & $+0.01$ & $[-0.41, +0.39]$ & $[-0.43, +0.44]$ & 0.981 & 0.981 \\
\bottomrule
\end{tabular}
\caption{Pearson correlation between $E-I$ Index and authored--received gap across the 21 main communities. Bootstrap CIs are two-stage (communities $\times$ users). $p_{\text{perm}}$: permutation $p$-value (10{,}000 permutations). $q$: Benjamini--Hochberg over all ten tests.}
\label{tab:ei_gap_21}
\end{table}

\paragraph{Random subsets.}
To check that the association does not depend on which communities are included, we draw 2{,}000 random subsets of 5, 10 and 15 communities from the 21 and recompute the cluster-level correlation for each (\Cref{tab:ei_gap_robust}). Random subsets give a median $r$ close to the full-sample value at every size. With 15 communities, 98.8--99.9\% of random draws give a positive correlation for rhetorical style, topic, visual type and visual consequence. For emotion, the share is 91.3\%.

\paragraph{Community size and activity.}
The $E-I$ Index is at most moderately related to community size and activity. Its correlations with log community size, median user activity and the share of low-activity users are small ($|r| \leq 0.21$), and its correlation with log mean user activity is moderate ($r = 0.31$, 95\% CI $[-0.05, 0.58]$). None of these correlations is significant (all $p_{\text{perm}} > 0.16$), but with 21 communities, moderate associations cannot be ruled out, so we also control for size and activity directly. We compute partial correlations between $E-I$ and the cluster-level gap, using residuals on log community size alone and on log community size plus log mean user activity. Controlling for log community size leaves the association essentially unchanged in all five dimensions: $r = 0.49$--$0.54$ for rhetorical style, topic, visual type and visual consequence, and $r = 0.19$ for emotion (original: $0.50$--$0.56$ and $0.21$). Adding log mean user activity weakens it to $r = 0.37$--$0.45$ for the four non-emotion dimensions, which stay positive, while the weak association for emotion disappears ($r = -0.01$; \Cref{tab:ei_gap_robust}).

\begin{table}[h]
\centering
\small
\begin{tabular}{lcccccc}
\toprule
 & \multicolumn{3}{c}{Median $r$} & & \multicolumn{2}{c}{Partial $r$} \\
\cmidrule(lr){2-4}\cmidrule(lr){6-7}
Dimension & $k{=}5$ & $k{=}10$ & $k{=}15$ & \% pos. & size & size + activity \\
\midrule
Emotion            & $0.20$ & $0.22$ & $0.22$ & 91.3 & $+0.19$ & $-0.01$ \\
Rhetoric           & $0.51$ & $0.50$ & $0.50$ & 99.9 & $+0.49$ & $+0.37$ \\
Topic              & $0.51$ & $0.54$ & $0.54$ & 98.8 & $+0.53$ & $+0.43$ \\
Visual Type        & $0.53$ & $0.56$ & $0.56$ & 98.9 & $+0.54$ & $+0.45$ \\
Visual Consequence & $0.52$ & $0.55$ & $0.55$ & 98.8 & $+0.54$ & $+0.44$ \\
\bottomrule
\end{tabular}
\caption{Robustness of the cluster-level E-I--gap correlation. \emph{Median $r$}: median over 2{,}000 random subsets of $k$ communities. \emph{\% pos.}: share of random 15-community subsets with $r > 0$. Partial $r$ controls for log size, or log size and log mean user activity.}
\label{tab:ei_gap_robust}
\end{table}

The association between content and network isolation depends on the scale of observation. At the cluster level, content homogeneity tracks a community's $E-I$ Index consistently, but only moderately. At the individual user level, the association disappears. Echo-chamber-like content patterns thus appear to be a property of how communities aggregate at the cluster level, not a uniform feature of every user's exposure within an isolated community. Part of the user-level null likely reflects measurement noise. The user-level gap is driven strongly by activity: it correlates with the share of low-activity users at $r = 0.64$ for rhetoric and $r = 0.83$ for emotion. For users with few posts, individual authored and received distributions are estimated imprecisely.

With 21 communities, statistical power is limited. For topic, visual type, and visual consequence, the two-stage bootstrap intervals include zero by a small margin, while the Fisher-$z$ intervals exclude it. Only the rhetoric bootstrap interval excludes zero. We therefore read the cluster-level result as a consistent, moderate association rather than a precise estimate of its strength.

\section{Engagement Prediction: Feature List}

\label{app:feature_list}
The final model uses 50 features. For the grouped importance analysis (\Cref{tab:global_grouped_importance}), the Media format, Topic and theme, and Named entities groups below are aggregated into Content and style.

\begin{description}\raggedright

\item[Historical performance (2)] \texttt{user\_lag1}, \texttt{user\_rolling5\_mean}

\item[User identity (3)] \texttt{user\_type}, \texttt{actor\_type}, \texttt{verified}

\item[Content and style (37)]\leavevmode
\begin{itemize}\raggedright
    \item Affect and style (14): \texttt{sentiment}, \texttt{dominant\_emotion}, \texttt{rhetorical\_style}, and 11 emotion binary flags (anger, anticipation, disgust, fear, joy, love, optimism, pessimism, sadness, surprise, trust)
    \item Media format (1): \texttt{label\_type} (text, photo, meme, data visualisation, poster, illustration, collage)
    \item Topic and theme (3): \texttt{topic}, \texttt{theme}, \texttt{label\_consequences}
    \item Named entities (19): \texttt{ner\_count} and 18 NER-type binary flags (person, org, gpe, loc, fac, norp, event, date, time, ordinal, cardinal, quantity, percent, money, law, language, product, work of art)
\end{itemize}

\item[Temporal (6)] year, month, day of week, hour of day, \texttt{is\_weekend}, \texttt{is\_peak\_hours}

\item[Network context (2)] \texttt{community\_id}, \texttt{cluster}

\end{description}
\section{Engagement Prediction: Feature Importance}
\label{app:engagement_importance}

\Cref{tab:engagement_importance_features} reports the strongest individual predictors for the global engagement model. Importance is measured by permutation importance on the held-out test set.
\begin{table*}[ht]
\centering
\small
\setlength{\tabcolsep}{4pt}
\begin{tabularx}{\textwidth}{@{}r l r l X@{}}
\toprule
\textbf{Rank} & \textbf{Feature} & \textbf{Importance} & \textbf{Group} & \textbf{Description} \\
\midrule
1 & \texttt{user\_rolling5\_mean} & 0.2312 & Historical performance
& Mean engagement of the user's previous five tweets. \\

2 & \texttt{user\_lag1} & 0.1195 & Historical performance
& Engagement of the user's immediately preceding tweet. \\

3 & \texttt{user\_type} & 0.0707 & User identity
& Behavioral participation type: authored only, received only, or both authored and received. \\

4 & \texttt{verified} & 0.0130 & User identity
& Whether the user account is verified. \\

5 & \texttt{actor\_type} & 0.0099 & User identity
& Predicted actor category, such as Citizen, NGO, Organization, Journalist, Politician, Activist, or Scientist/Academic. \\

6 & \texttt{label\_type} & 0.0096 & Content and style
& Visual format of the tweet image, such as text, photo, meme, or data visualisation. \\

7 & \texttt{rhetorical\_style} & 0.0080 & Content and style
& Classified rhetorical framing of the tweet, such as emotional appeal, logical reasoning, positive self-construction, or negative representation. \\

8 & \texttt{dominant\_emotion} & 0.0079 & Content and style
& Highest-scoring emotion label assigned to the tweet. \\

9 & \texttt{ner\_count} & 0.0063 & Content and style
& Number of named entities detected in the tweet text. \\

10 & \texttt{sentiment} & 0.0059 & Content and style
& Predicted sentiment label of the tweet: positive, neutral, or negative. \\
\bottomrule
\end{tabularx}
\caption{Top-10 individual predictors of the global engagement model, ranked by permutation importance on the held-out test set. Groups follow the taxonomy in \Cref{app:feature_list}.}
\label{tab:engagement_importance_features}
\end{table*}

\section{Tabular Foundation-Model Benchmark}
\label{app:tfm-comparison}

\paragraph{Evaluation protocol.}
We evaluate whether pretrained tabular foundation models can recover
the engagement signal learned by the AutoGluon ensemble using only
limited task-specific labeled data. We use the same feature matrix,
chronological split, target, and held-out test set as the global
engagement experiment. The training split contains 1{,}474{,}989
tweets, and all models are evaluated on the same 316{,}070 test
tweets. The target is $\log(1+y)$, where $y$ is total engagement, and
predictions are transformed back with $\operatorname{expm1}$ when
computing MAE.

TabFM~\citep{tabfm} and TabPFN~v3~\citep{tabpfn3} make predictions by
conditioning on labeled examples sampled from the chronological
training split instead of fitting task-specific model parameters
through gradient-based optimization. At each context size, all models
use the same sampled rows. CatBoost~\citep{prokhorenkova2018catboost}
and LightGBM~\citep{ke2017lightgbm} are trained on those rows to
provide matched conventional baselines. We selected these model
families because they were the strongest standalone
gradient-boosting methods in the original AutoGluon benchmark.

The full-data AutoGluon result from the original experiment (RMSLE $=1.274$, MAE
$=32.04$) is the point estimate reported in \Cref{tab:engagement-results}. It was not
recomputed within the context-size sweep and is therefore used only as
a descriptive reference.

TabFM can average predictions from multiple estimator variants that
apply different preprocessing or arrangements to the same labeled
context. We use a single-estimator configuration because it is the
only setting that is computationally feasible across the complete
1{,}000--50{,}000 context-size range. The 20{,}000-example TabFM
result averages three random context draws; all other reported results
average five.

Because recent user engagement is included among the predictors, the
benchmark assumes an online setting in which engagement with an
earlier tweet is observed before a later tweet by the same user is
scored.
\begin{table*}[ht]
\centering
\small
\setlength{\tabcolsep}{4pt}
\begin{tabular}{@{}lccccccc@{}}
\hline
\textbf{Model}
& \textbf{1k}
& \textbf{5k}
& \textbf{10k}
& \textbf{20k}
& \textbf{30k}
& \textbf{50k}
& \textbf{Full} \\
\hline
TabFM
& 1.302 / 32.43
& 1.263 / 32.02
& 1.260 / 31.90
& 1.260 / 31.93$^{\dagger}$
& 1.272 / 32.04$^{\ddagger}$
& 1.289 / 32.44$^{\ast}$
& -- \\
TabPFN~v3
& 1.308 / 32.36
& 1.277 / 31.95
& 1.277 / 31.99
& 1.274 / 31.97
& 1.270 / 31.97
& 1.265 / 31.95
& -- \\
CatBoost
& 1.360 / 32.96
& 1.302 / 32.36
& 1.285 / 32.22
& 1.274 / 32.13
& 1.269 / 32.04
& 1.262 / 31.97
& -- \\
LightGBM
& 1.424 / 33.72
& 1.343 / 32.89
& 1.316 / 32.73
& 1.289 / 32.43
& 1.281 / 32.25
& 1.268 / 32.09
& -- \\
AutoGluon ensemble
& --
& --
& --
& --
& --
& --
& 1.274 / 32.04 \\
\hline
\end{tabular}
\caption{
Detailed test-set comparison across labeled-data budgets. Each cell
reports RMSLE / MAE. For the foundation models, the column heading
denotes the number of labeled in-context examples; for CatBoost and
LightGBM, it denotes the number of training rows. Results are means
over five random context draws unless noted otherwise. The AutoGluon
value is the full-data AutoGluon point estimate, based on 1{,}474{,}989 training rows.
$^{\dagger}$Based on three random context draws.
$^{\ddagger}$Five-draw mean $1.2721\pm0.0217$ RMSLE and
$32.04\pm0.25$ MAE.
$^{\ast}$Five-draw mean $1.2891\pm0.0185$ RMSLE and
$32.44\pm0.58$ MAE, evaluated on an H100 GPU. TabFM uses the
single-estimator configuration throughout; a multi-estimator
configuration was not evaluated at 50{,}000 examples because of its
memory requirements.
}
\label{tab:pfn_detailed}
\end{table*}

\paragraph{Results.}

The foundation models show their largest advantage at small labeled-data
budgets. With 1{,}000 labeled examples, TabFM achieves an RMSLE of
$1.302\pm0.008$ and TabPFN~v3 achieves $1.308\pm0.008$, compared with
$1.360\pm0.011$ for CatBoost and $1.424\pm0.015$ for LightGBM on the
same sampled rows. Relative to the matched CatBoost baseline, both
foundation models reduce RMSLE by approximately 0.05--0.06.

TabFM reaches an RMSLE of 1.263 with 5{,}000 examples and remains near
1.260 through 20{,}000 examples. These values are lower than the full-data AutoGluon result from the original engagement experiment while using only
0.34--1.36\% of its training rows. The AutoGluon result serves only as
a descriptive reference because it was not recomputed within the
matched context-size sweep.

The two foundation models exhibit different scaling behavior as the
context grows. TabPFN~v3 improves steadily from 1.308 at 1{,}000
examples to 1.265 at 50{,}000 examples. In contrast, TabFM reaches its
best performance between 5{,}000 and 20{,}000 examples before its mean
RMSLE increases to $1.272\pm0.022$ at 30{,}000 examples and
$1.289\pm0.019$ at 50{,}000 examples. Variation across sampled
contexts also increases at larger context sizes.

The conventional baselines gradually close the initial gap as more
training data become available. CatBoost reaches 1.274 at 20{,}000
training rows and $1.262\pm0.003$ at 50{,}000 rows, compared with
$1.265\pm0.003$ for TabPFN~v3. LightGBM reaches 1.268 at 50{,}000
rows. Overall, the results demonstrate a label-efficiency advantage
for the evaluated tabular foundation models rather than a universal
accuracy advantage over gradient boosting. TabFM performs best with a
few thousand labeled examples, whereas TabPFN~v3 continues to improve
as the available context increases.

Together, these results show that the released \textit{ClimateWeb} features
support both conventional supervised learners and pretrained tabular
foundation models while requiring substantially different amounts of
task-specific labeled data.

\begin{figure*}[t]
    \centering
    \includegraphics[width=\textwidth]
        {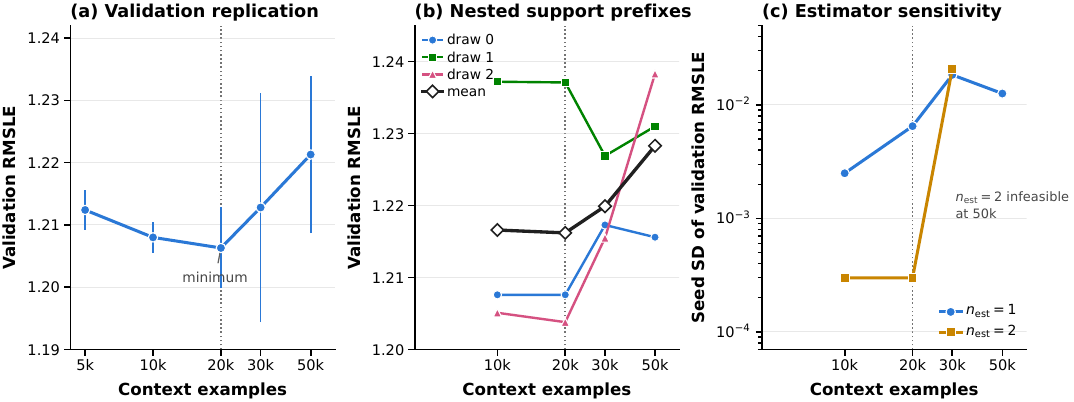}
    \caption{
        Follow-up validation checks of TabFM's high-context behavior.
        (a) Replication on a separate validation subset. Points show
        mean validation RMSLE and one standard deviation over five
        independently sampled support sets.
        (b) Expansion of three fixed support sets. Each colored line
        begins with an independently sampled 50{,}000-example set;
        smaller contexts are nested within that set, so increasing the
        context retains all previously included examples and only adds
        new ones. The black line shows the mean across the three sets.
        (c) Effect of averaging one or two internal estimators on
        variation across runs. Averaging reduces variation at
        10{,}000 and 20{,}000 examples, but not at 30{,}000; two
        estimators were not feasible at 50{,}000 examples. Dotted
        lines mark 20{,}000 examples. These experiments assess whether
        the observed upturn recurs under alternative evaluation and
        support-set constructions; they do not identify its internal
        cause.
    }
    \label{fig:tabfm-high-context}
\end{figure*}

\paragraph{High-context behavior of TabFM.}
TabFM's test RMSLE increases between 20{,}000 and 50{,}000 context
examples. We conduct three follow-up validation experiments to test
whether this increase is robust to the evaluation split, support-set
construction, and estimator configuration. Specifically, we ask
whether the increase appears on a different validation split, whether
it persists when a fixed support set is expanded rather than replaced,
and whether averaging additional internal estimators reduces the
observed variability. \Cref{fig:tabfm-high-context} summarizes these
experiments. They evaluate the robustness of the observed pattern but
are not designed to identify its underlying mechanism.

Panel~(a) tests whether the increase in RMSLE is specific to the test
split. On a separate 50{,}000-tweet validation subset, mean RMSLE in
the single-estimator configuration decreases from
$1.2124\pm0.0032$ at 5{,}000 context examples to
$1.2063\pm0.0065$ at 20{,}000, before increasing to
$1.2128\pm0.0184$ at 30{,}000 and
$1.2213\pm0.0126$ at 50{,}000. The validation results show the same
pattern as the test results, with the lowest RMSLE at approximately
20{,}000 context examples followed by higher error at larger context
sizes.

Panel~(b) tests whether the increase results from sampling a different
support set at each context size. We independently sample three
ordered support sets of 50{,}000 examples and construct nested
contexts by taking successive prefixes. Each larger context therefore
contains all examples from the smaller context plus additional
examples.

Across the three support sets, mean validation RMSLE changes from
1.2166 at 10{,}000 examples to 1.2162 at 20{,}000, 1.2199 at
30{,}000, and 1.2283 at 50{,}000. For two support sets, RMSLE is
higher at 50{,}000 than at 20{,}000 examples; for the third, it is
slightly lower. The increase in mean RMSLE therefore remains when
contexts are expanded without replacing previously selected examples.
The different trajectories also show that performance depends on the
composition of the support set.

Panel~(c) tests whether averaging additional internal estimators
reduces variation in validation RMSLE. Increasing the number of
estimators from one to two reduces the standard deviation from 0.0025
to 0.0003 at 10{,}000 context examples and from 0.0065 to 0.0003 at
20{,}000 examples. At 30{,}000 examples, however, the standard
deviation changes only from 0.0184 to 0.0208. Estimator averaging
therefore reduces variation at smaller context sizes but does not
reduce the elevated variation at 30{,}000 examples. 

Together, these experiments show that the increase in RMSLE at larger
context sizes is reproducible across evaluation splits and persists,
on average, when contexts are expanded rather than independently
resampled. They also show that averaging two internal estimators does
not reduce the elevated variation at 30{,}000 examples. These
experiments do not identify the underlying mechanism. We therefore
draw a narrower empirical conclusion: on this task and under the
evaluated single-estimator configuration, TabFM achieves its lowest
observed error with approximately 5{,}000--20{,}000 context examples,
whereas larger contexts produce higher average error.

\paragraph{Computational characteristics.}
\Cref{tab:vram} summarizes the observed peak GPU memory. In the evaluated
single-estimator configuration, TabFM's memory use increases
approximately linearly with context size. A run with 50{,}000 context
examples requires 59.16\,GB on an H100 GPU. Under the observed
scaling, adding a second estimator would exceed the available 94\,GB
GPU memory, which is why the single-estimator configuration is used
throughout the main comparison.

TabPFN~v3 is substantially more memory-efficient in the evaluated
implementation. It processes 50{,}000 context examples with 2.84\,GB
of GPU memory and scales to 200{,}000 examples on an 11\,GB GPU. Its
validation RMSLE remains nearly unchanged between 100{,}000 and
200{,}000 examples, suggesting that performance has largely
plateaued by 50{,}000 context examples.

Both foundation models avoid task-specific gradient-based
optimization. A pretrained model can therefore be applied to a new
task by conditioning on a labeled support set rather than fitting new
model parameters.

These results should not be interpreted as evidence of lower runtime,
energy consumption, or end-to-end inference cost. The models were
evaluated on different hardware, and in-context prediction shifts part
of the adaptation cost from training to inference. Instead, the
experiments characterize the trade-off among label efficiency,
GPU-memory requirements, and context scalability. TabFM achieves its
best accuracy with relatively small labeled contexts, whereas
TabPFN~v3 scales to substantially larger contexts under tighter GPU
memory constraints.
\begin{table}[ht]
\centering
\small
\setlength{\tabcolsep}{5pt}
\begin{tabular}{@{}lrrl@{}}
\hline
\textbf{Model} &
\textbf{Context} &
\textbf{Peak VRAM} &
\textbf{Evaluation} \\
\hline
TabFM
& 1{,}000 & 9.6\,GB & Test \\
& 5{,}000 & 13.7\,GB & Test \\
& 10{,}000 & 18.7\,GB & Test \\
& 20{,}000 & 28.8\,GB & Test \\
& 30{,}000 & 38.9\,GB & Test \\
& 50{,}000 & 59.16\,GB & Test, H100 \\
\hline
TabPFN~v3
& 50{,}000 & 2.84\,GB & Test \\
& 200{,}000 & 4.62\,GB & Validation$^{\dagger}$ \\
\hline
\end{tabular}
\caption{
Observed peak GPU memory at representative context sizes. TabFM uses
the single-estimator configuration; its 1k--30k runs used 48\,GB GPUs
and its 50k run used a 94\,GB H100. TabPFN~v3 ran on an 11\,GB GPU.
These measurements summarize completed runs rather than a controlled
same-hardware memory comparison.
$^{\dagger}$The 200{,}000-example result is a validation-based
scalability check and is not included in the test-set accuracy
comparison.
}
\label{tab:vram}
\end{table}

\paragraph{Feature-importance agreement.}

To examine whether the foundation models rely on similar feature groups
as the AutoGluon ensemble, we compute grouped permutation importance
for TabFM and TabPFN~v3 using 10{,}000 context examples. Importance is
computed on 15{,}000 validation tweets with three permutation repeats.
\Cref{tab:feature_important_app} compares the resulting importance shares with those of the
AutoGluon ensemble.

\begin{table*}[ht]
\centering
\small
\setlength{\tabcolsep}{3.5pt}
\begin{tabular}{@{}lrrr@{}}
\hline
\textbf{Feature group}
& \textbf{TabFM}
& \textbf{TabPFN~v3}
& \textbf{AutoGluon} \\
\hline
Historical performance & 60.8\% & 72.4\% & 67.2\% \\
User identity & 25.9\% & 22.7\% & 17.9\% \\
Content and style & 10.5\% & 3.7\% & 12.4\% \\
Network context & 2.6\% & 1.1\% & 2.0\% \\
Temporal & 0.3\% & 0.0\% & 0.5\% \\
\hline
\end{tabular}
\caption{
Grouped permutation-importance shares for TabFM, TabPFN~v3, and the
full-data AutoGluon ensemble. All three model families identify
historical performance and user identity as the dominant predictive
signals. The magnitudes are not directly comparable because the models
and importance evaluations differ.
}
\label{tab:feature_important_app}
\end{table*}

Historical performance and user identity account for 86.7\% of TabFM's
grouped importance, 95.1\% of TabPFN~v3's, and 85.1\% of AutoGluon's.
All three learners recover the same broad ranking: historical
performance contributes the most, followed by user identity, whereas
content, network, and temporal features contribute substantially less.

Although the importance values are not directly comparable across
model families, the consistent feature-group ranking shows that the
trained AutoGluon ensemble and the two pretrained tabular foundation
models rely on similar predictive signals.

\section{AutoGluon}
\label{app:comm_eng}
\subsection{Global engagement prediction}
We train an AutoGluon ensemble \citep{erickson2020autogluon,fakoor2020fast,shi2021benchmarking}. On the test set, the global model achieves an RMSLE of 1.274 and an MAE of 32.04 interactions after predictions are transformed back to the original scale.

Permutation importance shows that user history dominates global engagement prediction (\Cref{tab:global_grouped_importance}). Historical performance accounts for 67.2\% of total importance, followed by user identity at 17.9\% and content and style at 12.4\%. Network context and temporal features contribute little at the global scale. The two strongest individual predictors are the mean engagement of a user's previous five tweets and the engagement of the immediately preceding tweet; detailed feature-level results are reported in \Cref{app:engagement_importance}.
\begin{table}[t]
\centering
\small
\setlength{\tabcolsep}{5pt}
\begin{tabular}{@{}lrr@{}}
\hline
\textbf{Feature group} & \textbf{Importance} & \textbf{Share} \\
\hline
Historical performance & 0.351 & 67.2\% \\
User identity & 0.094 & 17.9\% \\
Content and style & 0.065 & 12.4\% \\
Network context & 0.010 & 2.0\% \\
Temporal & 0.003 & 0.5\% \\
\hline
\end{tabular}
\caption{Grouped permutation importance for the global engagement model. Historical performance dominates global prediction, while content and style provide a smaller but meaningful signal. Full individual feature-importance results are reported in \Cref{app:engagement_importance}.}
\label{tab:global_grouped_importance}
\end{table}

\subsection{Community Specific Engagement prediction}

We focus this analysis on key actors in climate change discourse, as found by previous works, i.e., NGOs \cite{Weaver}, institutional actors \cite{convergence2024}, and citizen communities \cite{carrascopolaino2021citizen}, as proposed by the literature and confirmed in our network analysis. 
Comparing these models shows which features are most useful for predicting engagement and whether their importance differs across communities.

\Cref{tab:engagement-results} reports test-set performance for the global and community-specific engagement models.

The leading predictive signals also differ across community types (\Cref{tab:community_importance}). Here, tweet text refers to TF-IDF text extracted from the raw tweet text, distinguishing them from the derived content labels and text embeddings used elsewhere in the paper. In Type~I NGO communities, user history is the largest single feature group (13.2\%), though importance is spread across groups. In Type~II institutional communities, user history and TF-IDF text are the two leading feature groups for total-engagement prediction. In Type~III citizen communities, TF-IDF text is the strongest signal for retweet prediction.

These results show that the pattern observed in the global model does not hold across all community types. Prior engagement is more informative for NGO and institutional communities, whereas lexical content is more informative for predicting retweets in citizen communities. These differences reveal community-specific patterns in engagement prediction, but they do not show how to increase engagement.

\begin{table}[ht]
\centering
\small
\setlength{\tabcolsep}{5pt}
\begin{tabular}{@{}ll@{}}
\hline
\textbf{Type} & \textbf{Dominant feature group} \\
\hline
I: NGO & History (13.2\%) \\
II: Institutional & History + TF-IDF text (37.0\%) \\
III: Citizen & TF-IDF text (57.8\%) \\
\hline
\end{tabular}
\caption{Leading feature group(s) for community-specific engagement models; the share in parentheses is that group's permutation importance. TF-IDF text refers to lexical features extracted directly from the raw tweet text, distinct from derived content labels.}
\label{tab:community_importance}
\end{table}

\begin{table}[H]
\centering
\small
\setlength{\tabcolsep}{5pt}
\begin{tabular}{@{}llrr@{}}
\hline
\textbf{Model} & \textbf{Target} & \textbf{RMSLE} & \textbf{MAE} \\
\hline
Global & Total engagement & 1.274 & 32.04 \\
I: NGO & Reply-to-like ratio & 0.238$^{\dagger}$ & 0.07 \\
II: Institutional & Total engagement & 1.139 & 29.83 \\
III: Citizen & Retweets & 0.965 & 7.84 \\
\hline
\end{tabular}
\caption{Test-set engagement prediction results. Total engagement is defined as likes, retweets, and replies. Count targets are evaluated using RMSLE, computed as RMSE on $\log(1+y)$. $^{\dagger}$Type~I predicts a reply-to-like ratio rather than a count and is therefore evaluated using RMSE. MAE is reported in the original target units for interpretability. Scores are not directly comparable across rows because the targets differ.}
\label{tab:engagement-results}
\end{table}

\section{Engagement Benchmark Robustness}
\label{app:eng-robust}

\paragraph{Observation window.} Engagement counts were collected in Q1/2023, so
recent tweets had less time to accumulate interactions. If this truncation
biased the target, older tweets would show higher engagement. Across the
corpus, the opposite holds: mean $\log(1+y)$ rises from 1.36 in 2019Q1 to 1.83
in 2022Q4. Only December 2022 shows the dip expected from incomplete
accumulation (1.72 vs.\ 1.87 in November). Because the split is chronological,
all tweets at risk of incomplete accumulation fall in the test window
(June--December 2022). We therefore remove the newest one to four months from a
50{,}000-tweet test sample and, separately, subtract posting-month means from
targets and predictions, both at evaluation and after retraining on
month-demeaned targets (\Cref{tab:eng-window}). Excluding up to four months
changes any model's RMSLE by at most 0.015, in the same direction for all
models, and the gap between model families stays within 0.032--0.035. Removing
month effects at evaluation changes error by at most 0.005, and retraining on
month-demeaned targets changes it by at most a further 0.006. Horizon
differences therefore do not drive the model comparison, although they cannot
rule out age bias in individual labels.

\begin{table}[ht]
\centering
\small
\setlength{\tabcolsep}{5pt}
\begin{tabular}{@{}lrccc@{}}
\hline
\textbf{Test set} & \textbf{Tweets} & \textbf{Best tree} & \textbf{TabPFN~v3} & \textbf{TabFM} \\
\hline
Jun--Dec 2022          & 50{,}000 & 1.239 & 1.278 & 1.271 \\
excl.\ Dec             & 43{,}950 & 1.228 & 1.268 & 1.261 \\
excl.\ Nov--Dec        & 35{,}804 & 1.225 & 1.263 & 1.258 \\
excl.\ Oct--Dec        & 27{,}962 & 1.229 & 1.267 & 1.264 \\
excl.\ Sep--Dec        & 19{,}952 & 1.232 & 1.268 & 1.266 \\
Month-demeaned, evaluation & 50{,}000 & 1.239 & 1.273 & 1.270 \\
Month-demeaned, retrained  & 50{,}000 & 1.238 & 1.267 & 1.274 \\
\hline
\end{tabular}
\caption{Engagement error under varying observation horizons on a
50{,}000-tweet sample of the test split. The first five rows report RMSLE; the
month-demeaned rows report RMSE of $\log(1+y)$ after subtracting posting-month
means. Best tree is the best of CatBoost, LightGBM, XGBoost, and AutoGluon,
which lie within 0.002 of each other in every row.
}
\label{tab:eng-window}
\end{table}

\paragraph{Seen and unseen authors.} The chronological test split mixes two
regimes: 50.3\% of test tweets come from authors seen in training and 49.7\%
from unseen authors. Because history features use only a user's earlier
tweets, unseen authors can draw history from their earlier test-period tweets;
we additionally evaluate a strict cold start with all history features removed.
We further compare a user-disjoint split (no shared authors) with a random-row
split of identical size (98\% of test tweets by seen authors;
\Cref{tab:eng-authors}). Whether the author was seen in training is the
dominant factor (1.111 vs.\ 1.355 for the best tree model). Without history
features, all models outperform the constant baseline (best tree 1.399 vs.\
1.500 in the chronological cold start). Removing author overlap increases
RMSLE by 0.044 for the best tree model but only by 0.007 and 0.008 for the
foundation models. Under the user-disjoint cold start, the foundation models
achieve the lowest error (1.299 and 1.322 vs.\ 1.380), but this does not hold
under the chronological cold start (1.443 and 1.448 vs.\ 1.399), so we report
it as an observation rather than a general advantage.

\begin{table}[ht]
\centering
\small
\setlength{\tabcolsep}{5pt}
\begin{tabular}{@{}llcccc@{}}
\hline
\textbf{Split, test authors} & \textbf{Author history} & \textbf{Constant} & \textbf{Best tree} & \textbf{TabPFN~v3} & \textbf{TabFM} \\
\hline
Chronological, seen (50.3\%)   & available            & 1.554 & 1.111 & 1.136 & 1.146 \\
Chronological, unseen (49.7\%) & earlier test tweets  & 1.500 & 1.355 & 1.407 & 1.385 \\
Chronological, unseen (49.7\%) & none (cold start)    & 1.500 & 1.399 & 1.443 & 1.448 \\
Random-row (98\% seen)         & available            & --    & 1.074 & 1.112 & 1.114 \\
Random-row (98\% seen)         & none                 & --    & 1.286 & 1.294 & 1.303 \\
User-disjoint (0\% seen)       & available            & --    & 1.118 & 1.119 & 1.122 \\
User-disjoint (0\% seen)       & none                 & --    & 1.380 & 1.299 & 1.322 \\
\hline
\end{tabular}
\caption{Engagement RMSLE by author regime. Constant: training-set mean of
$\log(1+y)$. Best tree: best of CatBoost, LightGBM, XGBoost, and AutoGluon in
each row.
}
\label{tab:eng-authors}
\end{table}
\section{Datasheet for ClimateWeb}
\label{app:datasheet}

We document \textit{ClimateWeb} following the datasheet framework of
\citet{gebru2021datasheets}. Answers reference the main paper where
details are reported.

\subsection*{Motivation}

\medskip\noindent\textbf{\textit{For what purpose was the dataset created?}}\par
To enable the joint study of message content, user interactions, and
network structure in climate change communication, which previously
required assembling and annotating a corpus from scratch. Communication
research on climate discourse rarely releases its underlying data, and
existing AI datasets either preserve interaction structure without
content, or content without structure, and lack the authored/received
distinction that echo-chamber analysis requires (\Cref{sec:related}, \Cref{tab:dataset-comparison}).
\textit{ClimateWeb} was created to close this gap and to provide a
common substrate for method evaluation, demonstrated through two
example analyses (network-isolation prediction and engagement
prediction; \Cref{sec:analyses}).

\medskip\noindent\textbf{\textit{Who created the dataset and on behalf of which entity?}}\par
The dataset was created by the authors at the Data and Web Science Group, University of Mannheim, in collaboration with the Technical University of Munich.

\medskip\noindent\textbf{\textit{Who funded the creation of the dataset?}}\par
The work was supported by the state of Baden-Württemberg through bwHPC and by computing time on the high-performance computer HoreKa~2 at the National High-Performance Computing Center NHR@KIT, which is jointly supported by the Federal Ministry of Research, Technology and Space and the state governments participating in the NHR joint funding program. 

\medskip\noindent\textbf{\textit{Any other comments?}}\par
The corpus was collected through the Twitter Academic API in Q1/2023,
shortly before that access route was discontinued. Comparable data can
no longer be collected by independent researchers at this scale, which
is a central motivation for releasing the resource in a
privacy-preserving form.

\subsection*{Composition}

\medskip\noindent\textbf{\textit{What do the instances represent?}}\par
Nodes and edges of a knowledge graph. Node types: \emph{users},
\emph{tweets} (image-bearing posts matching
climate-change queries), and \emph{replies}. Edge types:
\texttt{tweeted} (user $\to$ tweet), \texttt{mentions} (tweet/reply
$\to$ user), and \texttt{in\_response\_to} (reply $\to$ tweet)
(\Cref{sec:dataset}, \Cref{fig:kg_schema}). On a subgraph which focuses on active users ($\geq 4$ interactions), we also have the \texttt{interacts} relationship between users.

\medskip\noindent\textbf{\textit{How many instances are there in total?}}\par
2{,}272{,}218 tweet nodes, 910{,}592 user nodes, and 2{,}784{,}446 reply nodes covering January
2019 through December 2022. Of the users, 212{,}697 (23.4\%) are
\emph{active} (connected to at least four tweets or replies) and carry
actor-type labels; 131{,}205 users additionally carry complete content
profiles, covering 2{,}107{,}128 tweets (85.6\% of content). Community
detection yields 21 communities with $\geq$500 members (107{,}283
users), and 6{,}264 users are flagged as brokers. 

\medskip\noindent\textbf{\textit{Does the dataset contain all possible instances, or is it a sample?}}\par
It is a filtered sample of $\mathbb{X}$ (formerly Twitter): all posts returned by
the Twitter Academic API for the queries ``climate change'' OR
``climatechange'' OR ``\#climatechange'' that were English-language,
contained at least one image, and were posted between January 2019 and
December 2022, as retrievable in Q1/2023. It is not a random sample of
climate discourse: keyword-based selection favors explicit mentions,
the image requirement selects for multimodal posts, and deleted or
protected content at collection time is absent.

\medskip\noindent\textbf{\textit{What data does each instance consist of?}}\par
Tweet nodes: engagement counts (likes, replies, retweets, quotes), five
image-derived visual labels (type, setting, consequences, climate
action, animals; \Cref{app:images}), topic (35 categories) and theme (5),
eleven emotion scores and a dominant emotion, sentiment, rhetorical
style, named-entity lists (18 types), a \emph{paraphrase} of the
original text, and a creation timestamp. User nodes: verification
status, actor type (7 classes), community ID, and broker flag. Reply
nodes: paraphrased text and timestamp. The full schema is in \Cref{tab:climateweb_schema}.
Original raw content --- verbatim text, images, usernames, and platform
identifiers --- is \emph{not} part of the release (see Preprocessing).

\medskip\noindent\textbf{\textit{Is there a label or target associated with each instance?}}\par
There is no single task label. The enrichment attributes above are
model-generated annotations with per-attribute validation (\Cref{tab:tweet_ext_overview}; \Cref{app:ha}). For the engagement benchmark, the target is derived from
the engagement counts.

\medskip\noindent\textbf{\textit{Is any information missing from individual instances?}}\par
Yes. Inactive users (697{,}895) carry no actor-type label; users
outside the profiled subset lack complete content profiles; reply
nodes carry no author metadata; retweet edges and the follower graph
are not part of the corpus (Limitations, \Cref{sec:discussion}). Engagement counts
are a Q1/2023 snapshot and may undercount interactions accrued later,
particularly for the youngest tweets.

\medskip\noindent\textbf{\textit{Are relationships between instances made explicit?}}\par
Yes, via the three edge types; derived user--user interaction edges
used for actor-type propagation are documented in \Cref{app:edges}.

\medskip\noindent\textbf{\textit{Are there recommended data splits?}}\par
Yes. The engagement benchmark uses a chronological 70/15/15
train/validation/test split (1{,}474{,}989 training and 316{,}070 test
tweets), released with the dataset so results are comparable across
papers.

\medskip\noindent\textbf{\textit{Are there errors, noise, or redundancies?}}\par
Annotations are model-generated and imperfect by design; per-attribute
weighted F1 (macro F1 for actor types) against human-annotated reference sets and inter-annotator
agreement ($\kappa$) are reported so users can calibrate their reliance
(\Cref{tab:tweet_ext_overview}; \Cref{app:ha}).
Actor types for all 212{,}697 active users are GNN predictions, validated
against 800 independent human labels (62.1\% accuracy, 53.4\% macro F1;
73.5\% accuracy against LLM-consensus labels).
Each prediction comes with a confidence score, and the LLM seed labels
and human labels are released alongside, marked by their label source.
Community assignments come from a heuristic (Leiden) and are stable
but not provably optimal. Automated (bot) accounts were not filtered
and are present to an unknown degree.

\medskip\noindent\textbf{\textit{Is the dataset self-contained, or does it rely on external resources?}}\par
Self-contained. Because platform identifiers are removed, instances
cannot be linked back to live platform content; this is deliberate.

\medskip\noindent\textbf{\textit{Does the dataset contain confidential data?}}\par
No. All content was publicly posted at collection time. It is
nevertheless treated as sensitive and released in transformed,
de-identified form under gated access.

\medskip\noindent\textbf{\textit{Does the dataset contain content that might be offensive or distressing?}}\par
Likely yes. Climate discourse on $\mathbb{X}$ includes hostile, denialist, and
harassing language as well as distressing topics (disasters, health
impacts). Paraphrasing preserves meaning, so such content persists in
paraphrased form. Users of the dataset should anticipate this.

\medskip\noindent\textbf{\textit{Does the dataset relate to people?}}\par
Yes; the instances derive from posts by individuals and organizations.

\medskip\noindent\textbf{\textit{Does the dataset identify subpopulations?}}\par
Only by discursive role (the seven actor types) and behavioral type.
No demographic attributes (age, gender, ethnicity, location) are
collected or inferred.

\medskip\noindent\textbf{\textit{Is it possible to identify individuals from the dataset?}}\par
Direct identification is prevented by removing all user and tweet identifiers, paraphrasing all text, and replacing images with categorical labels. Any identifying named entity detected is removed, along with any personal information. However, rich attributes combined with graph topology could in principle support structural re-identification attacks. We judge the transformed release plus gating to reduce these risks to a low level, and the terms of access prohibit re-identification attempts. 

\medskip\noindent\textbf{\textit{Does the dataset contain sensitive data (e.g., political opinions, health)?}}\par
No sensitive categories are collected as fields. However, stances on climate policy - which some jurisdictions treat as political opinion - are frequently inferable from the discourse itself, and occasional health-related content (e.g., climate--health topics) appears. This is a further reason for de-identification and gated,
research-only access.

\subsection*{Collection Process}

\medskip\noindent\textbf{\textit{How was the data acquired?}}\par
Via the Twitter Academic API in Q1/2023, retrieving tweets matching
the query terms together with attached images and metadata, including
author information and engagement metrics (\Cref{subsec:dataset_overview}).

\medskip\noindent\textbf{\textit{What mechanisms were used, and were they validated?}}\par
Platform-reported metadata was taken as-is. All enrichment attributes
were generated by the documented pipeline (\Cref{sec:dataset}) and validated
against human-annotated reference sets or, for topics, coherence
metrics (\Cref{tab:tweet_ext_overview}; \Cref{app:ha}).

\medskip\noindent\textbf{\textit{What was the sampling strategy?}}\par
Deterministic filtering (query terms, $\geq$1 image, English, Jan.\
2019--Dec.\ 2022); no probabilistic sampling.

\medskip\noindent\textbf{\textit{Who was involved in collection and annotation, and how were they compensated?}}\par
Collection and pipeline construction: the authors (University of Mannheim \& Technical University of Munich). Human reference annotations were produced by two independent annotators per batch with a third adjudicating (\Cref{app:ha}). 
The authors took the roles of the annotators and were not compensated for this effort.

\medskip\noindent\textbf{\textit{Over what timeframe was the data collected?}}\par
Content spans January 2019 -- December 2022; collection occurred in
Q1/2023. Engagement metrics reflect that snapshot.

\medskip\noindent\textbf{\textit{Were any ethical review processes conducted?}}\par
We did not request ethics board approval as we accessed only public social-media data.
The processing of public posts for scientific research relies on the
research provisions of applicable data protection law; the released
dataset is de-identified and transformed as described above.

\medskip\noindent\textbf{\textit{Was the data collected from individuals directly, or via third parties?}}\par
Via the platform's API; the individuals were not contacted.

\medskip\noindent\textbf{\textit{Were individuals notified, and did they consent?}}\par
No. Users posted publicly under the platform's terms of service, and
collection occurred under the Academic API's research terms;
individual notification at this scale is infeasible. As mitigation, the
release contains no identifiers, no verbatim text, and no images, and
access is gated for research purposes.

\medskip\noindent\textbf{\textit{Is there a mechanism to revoke consent / request removal?}}\par
Because identifiers are removed, individual records cannot be looked up by account, by design. Users who wish to have content removed can contact the corresponding author (katharina.prasse@uni-mannheim.de); we will act on such requests promptly.

\subsection*{Preprocessing, Cleaning, and Labeling}

\medskip\noindent\textbf{\textit{Was any preprocessing/labeling done?}}\par
Yes, two kinds. (1)~\emph{Enrichment}: sentiment (XLM-T), emotion
(TweetNLP), rhetorical style (few-shot Qwen2.5-7B-Instruct), named
entities (spaCy \texttt{en\_core\_web\_trf}), topics/themes (BERTopic
with LLM-based consolidation), image labels (captioning mapped to a
five-category climate scheme; \Cref{app:images}), actor types (LLM-ensemble
seed labels propagated by a GraphSAGE GNN), communities (Leiden), and
brokerage (betweenness + cross-edge criteria). Per-attribute
validation is reported in \Cref{tab:tweet_ext_overview,tab:actor_per_class,tab:llm_models,tab:llm_labeling} and \Cref{app:ha}. (2)~\emph{Anonymization}: removal of all user and tweet identifiers, removal of minutes and seconds from the timestamps, and replacement of every image with its five categorical labels. We generate image captions for each image and remove personal information from both texts (tweets \& replies) and image captions. To this end, we use spaCy \cite{spacy} and Presidio \cite{presidio} to detect personal information and replace it with its tag. We check with regex for any missed content and prompt an LLM to detect any criminal, minor-identifying, or self-harm content. Finally, the texts are paraphrased by an LLM. Gemma4-31B is used for image caption generation, content removal, and paraphrasing.  

\medskip\noindent\textbf{\textit{Was the raw data saved in addition to the preprocessed data?}}\par The raw corpus is not distributed. While researching the corpus, we will retain the raw data. Upon completion of this research project, we will delete the raw data and only maintain the anonymized version.

\medskip\noindent\textbf{\textit{Is the preprocessing software available?}}\par
Yes; the construction and evaluation code and an example workflow are released with the dataset at \url{https://climateweb.github.io/}.

\subsection*{Uses}

\medskip\noindent\textbf{\textit{Has the dataset been used for any tasks already?}}\par
Yes: the two example analyses in the main paper --- network-isolation
(polarization) prediction and engagement prediction, including a
data-efficiency benchmark of tabular foundation models (\Cref{sec:analyses}, \Cref{app:tfm-comparison}).

\medskip\noindent\textbf{\textit{What other tasks could the dataset be used for?}}\par
Community detection and brokerage analysis at realistic scale; graph
learning benchmarks; thematic and visual-frame analyses of climate
discourse; studies of actor roles and audience composition; method
development for echo-chamber measurement using the authored/received
design; comparisons across model families (tree-based, GNN, tabular
foundation models).

\medskip\noindent\textbf{\textit{Is there anything about the composition or preprocessing that might impact future uses?}}\par
Yes, four things. (1)~Text is paraphrased: results that depend on
verbatim wording (e.g., TF-IDF features, which dominate retweet
prediction in citizen communities, \Cref{tab:community_importance}) will not reproduce exactly
from the released text; the precomputed feature columns used in the
paper's benchmarks are therefore included in the release. (2)~The
corpus covers English-language, image-bearing posts only; findings may
not generalize to text-only or non-English discourse. (3)~Engagement
counts are a Q1/2023 snapshot. (4)~Annotations carry quantified noise;
downstream users should propagate the reported per-attribute
uncertainty rather than treating labels as ground truth.

\medskip\noindent\textbf{\textit{Are there tasks for which the dataset should not be used?}}\par
Yes. It must not be used to re-identify, profile, surveil, or target
individuals or accounts; to make decisions about individuals; or to
infer sensitive characteristics of identifiable persons. It is not
suitable for real-time monitoring (fixed 2019--2022 window) or for
training systems intended to manipulate rather than understand
discourse.

\subsection*{Distribution}

\medskip\noindent\textbf{\textit{How and when will the dataset be distributed?}}\par
As a gated dataset on HuggingFace for research purposes, together with code and an example workflow, upon acceptance. 

\medskip\noindent\textbf{\textit{Will the dataset be distributed under a license or terms of use?}}\par
As a gated dataset on HuggingFace for research purposes, together with code and an example workflow, linked from \url{https://climateweb.github.io/}.

\medskip\noindent\textbf{\textit{Have any third parties imposed restrictions on the data?}}\par
The original posts remain the intellectual property of their authors
and the platform; for this reason the release contains derived
representations rather than original content.

\medskip\noindent\textbf{\textit{Do export controls or other regulatory restrictions apply?}}\par
None known.

\subsection*{Maintenance}

\medskip\noindent\textbf{\textit{Who will maintain the dataset, and how can they be contacted?}}\par
The dataset is maintained by the authors at the University of Mannheim. Questions, corrections, and removal requests can be sent to the corresponding author (katharina.prasse@uni-mannheim.de) or raised via the project website (\url{https://climateweb.github.io/}).

\medskip\noindent\textbf{\textit{Will the dataset be updated? Is there an erratum mechanism?}}\par
The corpus itself is a fixed historical snapshot and will not grow.
Corrections to annotations or metadata will be released as versioned
updates on the hosting platform, with a changelog serving as the
erratum record.

\medskip\noindent\textbf{\textit{Will older versions continue to be supported?}}\par
Yes; hosting-platform versioning keeps prior releases retrievable so
published results remain reproducible against the version they used.

\medskip\noindent\textbf{\textit{Is there a mechanism for others to contribute?}}\par
Extensions (e.g., additional annotation layers) can be proposed via
the dataset page; accepted contributions will be released as clearly
versioned, attributed layers rather than silent modifications.


\makeatletter
\@ifundefined{isChecklistMainFile}{
  \newif\ifreproStandalone
  \reproStandalonetrue
}{
  \newif\ifreproStandalone
  \reproStandalonefalse
}
\makeatother

\ifreproStandalone
\documentclass[letterpaper]{article}
\usepackage[submission]{aaai2027}
\setlength{\pdfpagewidth}{8.5in}
\setlength{\pdfpageheight}{11in}
\frenchspacing

\begin{document}
\fi
\setlength{\leftmargini}{20pt}
\makeatletter\def\@listi{\leftmargin\leftmargini \topsep .5em \parsep .5em \itemsep .5em}
\def\@listii{\leftmargin\leftmarginii \labelwidth\leftmarginii \advance\labelwidth-\labelsep \topsep .4em \parsep .4em \itemsep .4em}
\def\@listiii{\leftmargin\leftmarginiii \labelwidth\leftmarginiii \advance\labelwidth-\labelsep \topsep .4em \parsep .4em \itemsep .4em}\makeatother

\setcounter{secnumdepth}{0}
\renewcommand\thesubsection{\arabic{subsection}}
\renewcommand\labelenumi{\thesubsection.\arabic{enumi}}

\newcounter{checksubsection}
\newcounter{checkitem}[checksubsection]

\newcommand{\checksubsection}[1]{%
  \refstepcounter{checksubsection}%
  \paragraph{\arabic{checksubsection}. #1}%
  \setcounter{checkitem}{0}%
}

\newcommand{\checkitem}{%
  \refstepcounter{checkitem}%
  \item[\arabic{checksubsection}.\arabic{checkitem}.]%
}
\newcommand{\question}[2]{\normalcolor\checkitem #1 #2 \color{blue}}
\newcommand{\ifyespoints}[1]{\makebox[0pt][l]{\hspace{-15pt}\normalcolor #1}}

\section*{Reproducibility Checklist}

\vspace{1em}
\hrule
\vspace{1em}


\checksubsection{General Paper Structure}
\begin{itemize}

\question{Includes a conceptual outline and/or pseudocode description of AI methods introduced}{(yes/partial/no/NA)}
yes

\question{Clearly delineates statements that are opinions, hypothesis, and speculation from objective facts and results}{(yes/no)}
yes

\question{Provides well-marked pedagogical references for less-familiar readers to gain background necessary to replicate the paper}{(yes/no)}
yes

\end{itemize}
\checksubsection{Theoretical Contributions}
\begin{itemize}

\question{Does this paper make theoretical contributions?}{(yes/no)}
no

	\ifyespoints{\vspace{1.2em}If yes, please address the following points:}
        \begin{itemize}
	
	\question{All assumptions and restrictions are stated clearly and formally}{(yes/partial/no)}
	Type your response here

	\question{All novel claims are stated formally (e.g., in theorem statements)}{(yes/partial/no)}
	Type your response here

	\question{Proofs of all novel claims are included}{(yes/partial/no)}
	Type your response here

	\question{Proof sketches or intuitions are given for complex and/or novel results}{(yes/partial/no)}
	Type your response here

	\question{Appropriate citations to theoretical tools used are given}{(yes/partial/no)}
	Type your response here

	\question{All theoretical claims are demonstrated empirically to hold}{(yes/partial/no/NA)}
	Type your response here

	\question{All experimental code used to eliminate or disprove claims is included}{(yes/no/NA)}
	Type your response here
	
	\end{itemize}
\end{itemize}

\checksubsection{Dataset Usage}
\begin{itemize}

\question{Does this paper rely on one or more datasets?}{(yes/no)}
yes

\ifyespoints{If yes, please address the following points:}
\begin{itemize}

	\question{A motivation is given for why the experiments are conducted on the selected datasets}{(yes/partial/no/NA)}
	yes

	\question{All novel datasets introduced in this paper are included in a data appendix}{(yes/partial/no/NA)}
	partial

	\question{All novel datasets introduced in this paper will be made publicly available upon publication of the paper with a license that allows free usage for research purposes}{(yes/partial/no/NA)}
	yes

	\question{All datasets drawn from the existing literature (potentially including authors' own previously published work) are accompanied by appropriate citations}{(yes/no/NA)}
	yes

	\question{All datasets drawn from the existing literature (potentially including authors' own previously published work) are publicly available}{(yes/partial/no/NA)}
	partial

	\question{All datasets that are not publicly available are described in detail, with explanation why publicly available alternatives are not scientifically satisficing}{(yes/partial/no/NA)}
	yes

\end{itemize}
\end{itemize}

\checksubsection{Computational Experiments}
\begin{itemize}

\question{Does this paper include computational experiments?}{(yes/no)}
yes

\ifyespoints{If yes, please address the following points:}
\begin{itemize}

	\question{This paper states the number and range of values tried per (hyper-) parameter during development of the paper, along with the criterion used for selecting the final parameter setting}{(yes/partial/no/NA)}
	partial

	\question{Any code required for pre-processing data is included in the appendix}{(yes/partial/no)}
	no

	\question{All source code required for conducting and analyzing the experiments is included in a code appendix}{(yes/partial/no)}
	no

	\question{All source code required for conducting and analyzing the experiments will be made publicly available upon publication of the paper with a license that allows free usage for research purposes}{(yes/partial/no)}
	yes
        
	\question{All source code implementing new methods have comments detailing the implementation, with references to the paper where each step comes from}{(yes/partial/no)}
	partial

	\question{If an algorithm depends on randomness, then the method used for setting seeds is described in a way sufficient to allow replication of results}{(yes/partial/no/NA)}
	yes

	\question{This paper specifies the computing infrastructure used for running experiments (hardware and software), including GPU/CPU models; amount of memory; operating system; names and versions of relevant software libraries and frameworks}{(yes/partial/no)}
	partial

	\question{This paper formally describes evaluation metrics used and explains the motivation for choosing these metrics}{(yes/partial/no)}
	yes

	\question{This paper states the number of algorithm runs used to compute each reported result}{(yes/no)}
	no

	\question{Analysis of experiments goes beyond single-dimensional summaries of performance (e.g., average; median) to include measures of variation, confidence, or other distributional information}{(yes/no)}
	yes

	\question{The significance of any improvement or decrease in performance is judged using appropriate statistical tests (e.g., Wilcoxon signed-rank)}{(yes/partial/no)}
	partial

	\question{This paper lists all final (hyper-)parameters used for each model/algorithm in the paper’s experiments}{(yes/partial/no/NA)}
	partial

\end{itemize}
\end{itemize}
\ifreproStandalone
\end{document}
\fi

\end{document}